\documentclass[
  aps,
  pra,
  reprint,
  superscriptaddress,
  nofootinbib,
  floatfix,
  longbibliography
]{revtex4-2}

\usepackage{amsmath}
\usepackage{amssymb}
\usepackage{mathtools}
\usepackage{bm}
\usepackage{graphicx}
\usepackage{booktabs}
\usepackage{placeins}
\usepackage{xcolor}
\usepackage{microtype}
\usepackage{hyperref}
\usepackage{orcidlink}
\newcommand{\PaperTitle}{%
Fixed-Measurement Quantum Realizability in the Tripartite Bell Scenario%
}

\newcommand{\AuthorOne}{%
Xiangyu Ma%
}

\newcommand{\AffiliationOne}{%
Jilin University, Changchun 130025, China%
}

\newcommand{\AuthorTwo}{%
Jaeha Lee%
}

\newcommand{\AffiliationTwo}{%
Institute of Industrial Science, The University of Tokyo, 5-1-5 Kashiwanoha,
Kashiwa, Chiba 277-8574, Japan%
}

\newcommand{\AuthorTwoEmail}{%
lee@iis.u-tokyo.ac.jp%
}

\hypersetup{
  hidelinks,
  pdftitle={\PaperTitle},
  pdfauthor={Xiangyu Ma and Jaeha Lee}
}

\DeclareMathOperator{\Tr}{Tr}
\DeclareMathOperator{\rank}{rank}

\DeclareMathOperator{\conv}{conv}

\newcommand{\ket}[1]{\lvert #1\rangle}
\newcommand{\bra}[1]{\langle #1\rvert}
\newcommand{\braket}[2]{\langle #1 \mid #2\rangle}
\newcommand{\ketbra}[2]{\lvert #1\rangle\!\langle #2\rvert}

\newcommand{\tp}{\otimes}

\newcommand{\FSP}{\mathrm{FSP}}
\newcommand{\BSP}{\mathrm{BSP}}
\newcommand{\GME}{\mathrm{GME}}

\newtheorem{theorem}{Theorem}
\newtheorem{proposition}[theorem]{Proposition}
\newtheorem{lemma}[theorem]{Lemma}
\newtheorem{corollary}[theorem]{Corollary}

\makeatletter
\@ifundefined{proof}{%
  \newenvironment{proof}{%
    \par\noindent\textit{Proof.}\ }{%
    \par
  }%
}{}
\makeatother

\providecommand{\NumericalRadialMaxAbsError}{1.51\times 10^{-8}}

\providecommand{\NumericalReconstructionMaxCorrelationResidual}{2.22\times 10^{-16}}

\providecommand{\NumericalConditioningMaxRoundtripAbs}{1.22\times 10^{-7}}

\providecommand{\NumericalTotalCaseCount}{1480}

\begin{document}

\title{\PaperTitle}

\author{\AuthorOne\,\orcidlink{0009-0002-3320-1450}}
\affiliation{\AffiliationOne}
\author{\AuthorTwo}
\affiliation{\AffiliationTwo}
\email[Contact author: ]{\AuthorTwoEmail}

\date{\today}

\begin{abstract}
The physical interpretation of a full-correlation record in a Bell 
experiment depends on the calibrated observables used to obtain it. 
We determine exactly when eight three-body correlators can be reproduced 
by a three-qubit state under two fixed traceless dichotomic projective 
qubit observables per party. The existence of a compatible quantum state can 
be decided by checking explicit inequalities involving only the eight 
measured three-body correlations and the fixed measurement settings. When the 
two measurement directions at 
each party are linearly independent, this criterion is necessary 
and sufficient, and we explicitly construct a compatible quantum state 
whenever it holds. We also determine exactly whether the data can be 
produced by a biseparable state, thereby obtaining a direct criterion 
for genuine multipartite entanglement. Within the genuinely entangled
region, the same data give a necessary condition for compatibility with the
mixed-state \(W\) class, whose violation certifies GHZ-type entanglement.
For orthogonal measurements, 
our results give direct bounds on the familiar Mermin and Svetlichny 
combinations. For nondegenerate measurements, we also determine when
a product state across a given bipartition can reproduce the eight
correlators. Degenerate cases reduce to lower-party tests. The 
calibrated measurement directions remain explicit throughout, so all 
conditions can be checked directly from the observed correlations.
\end{abstract}

\maketitle

\section{Introduction}
\label{sec:introduction}

The Einstein--Podolsky--Rosen (EPR) argument \cite{einsteinCanQuantumMechanicalDescription1935}
questioned whether the quantum mechanical wave function provides a complete description of physical reality.
Bohm reformulated this argument using two spin-$1/2$ particles prepared
in the singlet state and, together with Aharonov, later examined the
relevance of two-photon polarization-correlation experiments to this
version of the EPR problem \cite{bohmQuantumTheory1951,bohmDiscussionExperimentalProof1957}.
In a separate theoretical development, Bohm constructed an explicit
deterministic hidden-variable formulation that reproduces the statistical
predictions of nonrelativistic quantum mechanics; for entangled systems,
however, its multiparticle dynamics is explicitly nonlocal \cite{bohmSuggestedInterpretationI1952,bohmSuggestedInterpretationII1952}.
Bell transformed this foundational question into testable constraints on correlations admitted by local hidden-variable
theories \cite{bellEinsteinPodolskyRosen1964}, and the Clauser--Horne--Shimony--Holt (CHSH) inequality
subsequently provided a formulation better suited to experimental
implementation \cite{clauserProposedExperimentTest1969}.
Violations of Bell inequalities were later observed in the optical
experiments of Freedman, Clauser, Aspect, and their collaborators
\cite{freedmanExperimentalTestLocal1972,aspectExperimentalTestsRealistic1981,aspectExperimentalRealizationEinsteinPodolskyRosenBohm1982,aspectExperimentalTestBells1982}.
Subsequent experiments progressively addressed the locality and detection
loopholes \cite{weihsViolationBellsInequality1998,roweExperimentalViolationBells2001,giustinaBellViolationUsing2013,christensenDetectionLoopholeFreeTestQuantum2013},
culminating in three landmark loophole-free Bell tests in 2015
\cite{hensenLoopholefreeBellInequality2015,giustinaSignificantLoopholeFreeTestBells2015,shalmStrongLoopholeFreeTest2015}.
These developments established Bell nonlocality as an experimentally
accessible feature of quantum correlations.

A Bell experiment is commonly specified by an $(n,m,d)$ scenario, where $n$ denotes the number of parties, $m$ the number of measurement settings per party, and $d$ the
number of possible outcomes \cite{brunnerBellNonlocality2014}. We focus on the tripartite $(3,2,2)$ scenario and its full-correlation sector. For two dichotomic settings
per party, the complete family of local constraints on full correlators was characterized independently by Werner and Wolf and
by \.{Z}ukowski and Brukner \cite{wernerWolfAllMultipartiteBell2001,zukowskiBellsTheoremGeneral2002}. For multiqubit realizations, these full correlators
can be viewed as selected contractions of the state's Pauli correlation tensor, whose components have been widely used to formulate criteria for multipartite and genuine
multipartite entanglement \cite{devicenteMultipartiteEntanglementDetection2011,laskowskiCorrelationtensorCriteriaGenuine2011}. Exact results in the minimal bipartite full-correlation
scenario include Tsirelson's quantum bounds \cite{cirelsonQuantumGeneralizationsBells1980}, Landau's two-point criterion \cite{landauEmpiricalTwopointCorrelation1988},
and Masanes's necessary and sufficient condition \cite{masanesNecessarySufficientCondition2003}. Le et al.\ subsequently gave a systematic geometric characterization of the
corresponding four-dimensional quantum correlation set \cite{leQuantumCorrelationsMinimal2023}. In the present work, we likewise retain only the eight
three-body full correlators. When both the quantum state and the measurement
observables are unknown, the correlation constraints are jointly nonlinear,
complicating the derivation of explicit realizability criteria.

Depending on which quantities are specified in advance, quantum-correlation
problems can be organized into three distinct formulations.
In the global formulation, both the state and the observables may vary;
in the fixed-state formulation, the state is prescribed while the observables vary;
and in the fixed-measurement formulation, the observables are prescribed while
the state varies \cite{leQuantumCorrelationsMinimal2023}. The Horodecki criterion \cite{horodeckiViolatingBellMixed1995}
addresses the fixed-state CHSH optimization problem: it determines the maximal
CHSH value attainable by a given two-qubit state over all local measurement directions.
For prescribed normalized observables in the same bipartite $(2,2,2)$ scenario,
Nogami and Lee derived a necessary and sufficient condition for a given correlator
table to be compatible with a quantum state \cite{nogamiNecessarySufficientCondition2025}.
Their subsequent work extended this fixed-measurement perspective to the
bipartite $(2,m,2)$ scenario and analyzed the associated device-dependent
correlation sets \cite{nogamiDualisticOperational2026}.
The present work develops the corresponding fixed-measurement realizability problem in the tripartite $(3,2,2)$ full-correlation sector.

Extending the fixed-measurement realizability problem to three qubits
introduces a richer entanglement structure. In addition to fully separable
and biseparable states, three-qubit systems admit genuinely multipartite
entangled states. Among pure states, genuine tripartite entanglement falls
into two inequivalent classes under stochastic local operations and classical
communication (SLOCC), represented by the Greenberger--Horne--Zeilinger
(GHZ) and \(W\) states \cite{greenbergerBellsTheoremWithout1990,
durThreeQubitsCan2000,acinCanonicalFormsThreeQubit2001}. The three-tangle
introduced by Coffman, Kundu, and Wootters distinguishes these two classes,
taking a nonzero value for GHZ-type states and vanishing for \(W\)-type
states \cite{coffmanDistributedEntanglement2000,durThreeQubitsCan2000}.
For mixed states, Ac\'in \emph{et al.} introduced a nested convex
classification into separable, biseparable, \(W\), and GHZ classes and
constructed entanglement witnesses to distinguish them
\cite{acinClassificationMixedThreequbit2001b,guhneTothEntanglementDetection2009}.

In a Bell experiment, however, the available correlations generally provide
only partial information about the underlying quantum state. The entanglement
properties that can be certified from these correlations depend on the
measurement assumptions. This dependence is illustrated by the familiar
Mermin and Svetlichny expressions \cite{merminExtremeQuantumEntanglement1990,
svetlichnyDistinguishingThreebodyTwobody1987c,
zukowskiBellsTheoremGeneral2002,bancalDefinitionsMultipartiteNonlocality2013}.
For the Mermin expression, the local hidden-variable bound is \(2\), whereas
biseparable states can attain \(2\sqrt{2}\) with arbitrary dichotomic
observables \cite{seevinckSufficientConditionsThreeparticle2002}. When each
party measures two orthogonal spin components, the biseparable bound reduces
to \(2\) \cite{tothAddendumSufficientConditions2005}. Knowledge of the
measurement geometry therefore allows a violation of the Mermin inequality
to certify genuine tripartite entanglement. This observation motivates a
more general question: given the full correlators and the calibrated
observables, which entanglement classes are compatible with the observed data?

Existing methods resolve complementary parts of this landscape.
Full-correlation Bell inequalities provide linear bounds for specified
locality or separability models, and correlation-tensor methods give
experimentally accessible sufficient criteria for multipartite entanglement
\cite{devicenteMultipartiteEntanglementDetection2011,
laskowskiCorrelationtensorCriteriaGenuine2011}.  A closely related family
bounds the antidiagonal matrix elements of a multiqubit state, in the
computational basis, by quantities accessible from a few measurement
settings: the Laskowski--\.Zukowski criterion for \(k\)-separable states
\cite{laskowskiDetectionNparticleEntanglement2005}, Uffink's quadratic Bell
inequalities \cite{uffinkQuadraticBellInequalities2002}, the GHZ-fidelity
condition of Seevinck and Uffink, which is built on the far off-diagonal
element \cite{seevinckSufficientConditionsThreeparticle2002}, and their later
hierarchical partial-separability conditions
\cite{seevinckPartialSeparabilityEntanglement2008}.
G\"uhne and Seevinck~\cite{guhneSeparabilityCriteriaGenuine2010}
derived bounds on the antidiagonal coherences of biseparable
three-qubit states in terms of their diagonal populations.
Hashemi Rafsanjani \emph{et al.}~\cite{hashemirafsanjaniGenuinelyMultipartiteConcurrence2012}
obtained an exact expression for the genuine multipartite concurrence
of multiqubit \(X\) states.
Bell inequalities can also witness aspects of multipartite
entanglement without characterizing the measurement devices
\cite{brunnerTestingStructureMultipartite2012}. When partial information
about the devices is available, it can be used to tighten separability
bounds and improve entanglement detection. For example, knowing only that
the chosen measurement configuration can produce nonlocal correlations
already yields stronger tests without requiring precise knowledge of the
measurement operators \cite{sunEntanglementDetectionLocal2026}. For unrestricted behaviors, the
Navascu\'es--Pironio--Ac\'in construction supplies a hierarchy of
semidefinite outer approximations that converges to the commuting-operator
correlation set \cite{navascuesBoundingSetQuantum2007,
navascuesConvergentHierarchy2008}.

At fixed calibration and fixed Hilbert-space dimension,
quantum realizability admits a direct finite-dimensional
state-space semidefinite formulation: one imposes
$\rho\succeq0$, $\operatorname{Tr}\rho=1$, together with
the eight linear correlator constraints. This gives an
exact numerical membership test for the quantum set.
Our analytic goal is to eliminate the density-matrix variables
and express the answer directly in terms of the measured correlators
and calibrated observables. In the tripartite $(3,2,2)$
full-correlation sector, we obtain a necessary and sufficient criterion,
construct a realizing state whenever it holds, and characterize exactly
the subset compatible with biseparable states.

The proof first rewrites the measured correlations in local Pauli bases fixed
by the calibrated measurement planes and then averages over a four-element
Pauli symmetry that leaves all eight correlators unchanged. This turns
positivity of the underlying state into explicit scalar inequalities. For
linearly independent measurement pairs, these inequalities are necessary and
sufficient for quantum realizability, and an explicit compatible state can be
constructed whenever they hold. A further condition characterizes exactly the
biseparable subset and hence gives an exact criterion for genuine multipartite
entanglement within the quantum-realizable set.  In measurement-adapted
coordinates, the quantum-realizable and biseparable-compatible regions are
the same for all nondegenerate measurement configurations. For a fixed
source state, the entanglement that can be certified depends on the choice
of measurement planes. For example, when all three parties measure the
standard \(W\) state in the \(XY\) plane, all eight three-body correlators
are zero and reveal no entanglement. Measurements in the \(YZ\) plane,
however, certify genuine tripartite entanglement for the same state.
Using the GHZ-fidelity bound of Ac\'in \emph{et al.}~\cite{acinClassificationMixedThreequbit2001b},
we further derive a necessary condition for compatibility with the
mixed-state \(W\) class, whose violation certifies GHZ-type entanglement.
Related antidiagonal structures
underlie earlier multipartite-entanglement criteria
\cite{laskowskiDetectionNparticleEntanglement2005,
uffinkQuadraticBellInequalities2002,
seevinckPartialSeparabilityEntanglement2008,
guhneSeparabilityCriteriaGenuine2010}, but their role here is different: they
support an exact inverse compatibility test for prescribed measurements. For
orthogonal measurements, Corollary~\ref{cor:mermin-svetlichny-orthogonal}
gives direct bounds for the familiar Mermin and Svetlichny correlation
combinations. For nondegenerate measurements,
Theorem~\ref{thm:bipartite-reduction} reduces realizability to a
two-qubit test when the two correlation slices associated with one
party are linearly dependent. Whenever the test is satisfied, we
obtain a product realization across the corresponding bipartition.
Degenerate measurement pairs lead to lower-party tests.
Independent semidefinite programs and constructive checks corroborate
the analytic results.

Section~\ref{sec:fixed-measurement-quantum} establishes the realizability
criterion, and Sec.~\ref{sec:entanglement-hierarchy} develops the
entanglement hierarchy.  Section~\ref{sec:bipartite-reductions} treats
data-induced and measurement-degenerate reductions, followed by the
discussion in Sec.~\ref{sec:discussion}.  The appendices contain the
algebraic and constructive proofs together with the numerical
cross-checks.

\section{Fixed-measurement quantum realizability}
\label{sec:fixed-measurement-quantum}

We ask when a three-qubit state can reproduce eight given three-body
correlators under fixed local measurements. For linearly independent
measurement pairs, we use Gram--Schmidt orthogonalization to express the
measured correlations in local Pauli bases. We then use the symmetries of
these correlations and the positive semidefiniteness of the density matrix
to derive a necessary and sufficient condition for quantum realizability.

\subsection{Fixed measurements and measurement-adapted coordinates}
\label{subsec:fixed-measurement-coordinates}

Alice, Bob, and Charlie each hold one qubit in
$\mathcal H=\mathcal H_A\tp\mathcal H_B\tp\mathcal H_C
\simeq(\mathbb C^2)^{\tp3}$, and
$\mathcal D(\mathcal H):=\{\rho:\rho\succeq0,\ \operatorname{Tr}\rho=1\}$
denotes the three-qubit state space.  Each party has two prescribed traceless
dichotomic projective observables, with measurement settings
$x,y,z\in\{1,2\}$ and outcomes in $\{+1,-1\}$.  We denote the calibrated
measurement configuration by
$\mathcal M=(A_1,A_2;B_1,B_2;C_1,C_2)$.  The part of the behavior considered
here consists of the eight three-body full correlators
\begin{equation}
  \gamma_{xyz}
  =\Tr\!\left[
    \rho\,A_x\tp B_y\tp C_z
  \right],
  \qquad x,y,z\in\{1,2\}.
  \label{eq:observed-full-correlations}
\end{equation}
One- and two-body marginal correlators are not prescribed.  We use the
Alice-first vector order
\begin{equation}
  \boldsymbol\gamma
  =\bigl(
    \gamma_{111},\gamma_{211},\gamma_{121},\gamma_{221},
    \gamma_{112},\gamma_{212},\gamma_{122},\gamma_{222}
  \bigr)^{\mathsf T}.
  \label{eq:gamma-ordering}
\end{equation}
The set of vectors reproduced by three-qubit states for the fixed
configuration $\mathcal M$ is denoted by $\mathcal Q_{\mathcal M}$.

\begin{figure*}[t]
  \centering
  \includegraphics[width=0.94\textwidth]
  {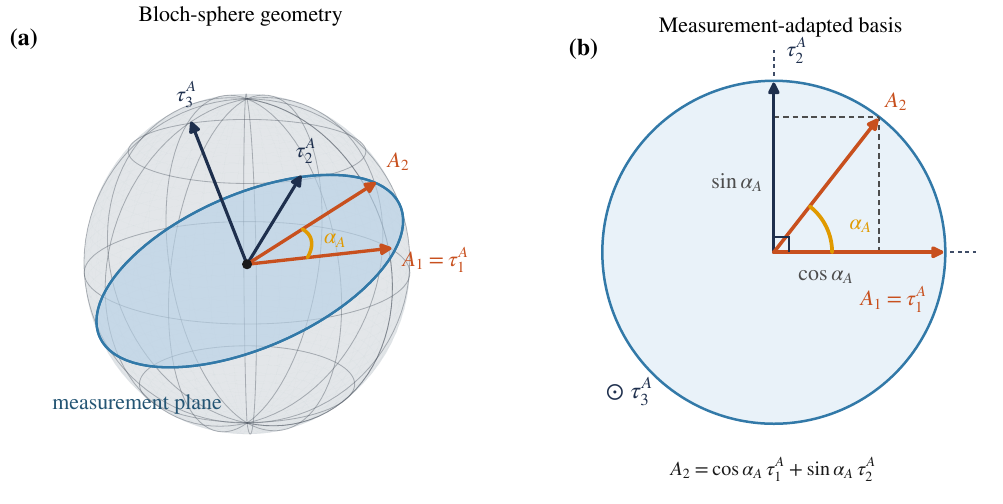}
  \caption{Construction of Alice's measurement-adapted local Pauli basis.
  (a) The directions $A_1$ and $A_2$ span the shaded measurement plane.
  They determine $\tau_1^A=A_1$, the orthogonal transverse direction
  $\tau_2^A$, and the longitudinal direction $\tau_3^A$.
  (b) The planar view shows
  $A_2=\cos\alpha_A\,\tau_1^A+\sin\alpha_A\,\tau_2^A$.
  All measurement and basis directions are unit Bloch vectors.  Extensions
  beyond the unit circle are graphical guides only.  Bob's and Charlie's
  local bases are constructed in the same way.}
  \label{fig:measurement-adapted-frame}
\end{figure*}

Let $\alpha_P\in[0,\pi]$ be the local measurement angle at party
$P\in\{A,B,C\}$.  We first consider nondegenerate measurement pairs,
$\alpha_P\in(0,\pi)$ for every party.  Each pair then determines a
measurement-adapted local Pauli basis satisfying
\begin{equation}
  \begin{aligned}
  A_1&=\tau_1^A,
  &A_2&=\cos\alpha_A\,\tau_1^A+\sin\alpha_A\,\tau_2^A,
  \\
  B_1&=\tau_1^B,
  &B_2&=\cos\alpha_B\,\tau_1^B+\sin\alpha_B\,\tau_2^B,
  \\
  C_1&=\tau_1^C,
  &C_2&=\cos\alpha_C\,\tau_1^C+\sin\alpha_C\,\tau_2^C.
  \end{aligned}
  \label{eq:adapted-local-frames}
\end{equation}
The local construction is illustrated for Alice in
Fig.~\ref{fig:measurement-adapted-frame}; Bob's and Charlie's bases are
obtained analogously.
Appendix~\ref{app:coordinate-transform} gives a detailed derivation of the
transformation from the measured correlators to these Pauli coordinates.
The transverse operators $\tau_1^P$ and $\tau_2^P$ span the measurement
plane.  The longitudinal operator $\tau_3^P$ is the oriented normal fixed by
$\tau_1^P\tau_2^P=i\tau_3^P$.  We choose local eigenvector phases so that,
in the associated $\tau_3$ eigenbasis,
\begin{equation*}
  \tau_1^P=X,
  \qquad
  \tau_2^P=Y,
  \qquad
  \tau_3^P=Z.
\end{equation*}
This convention fixes the phases of the sector coherences introduced below.
Section~\ref{subsec:measurement-planes} describes how the sector coherences of
a fixed source state change when the measurement planes change.

For $i,j,k\in\{1,2\}$, define the transverse Pauli strings and their
expectation values by
\begin{equation}
  T_{ijk}:=\tau_i^A\tp\tau_j^B\tp\tau_k^C,
  \qquad
  w_{ijk}:=\Tr(\rho T_{ijk}).
  \label{eq:transverse-string-definition}
\end{equation}
Their Alice-first vector order is
\begin{equation}
  \boldsymbol w
  =\bigl(
    w_{111},w_{211},w_{121},w_{221},
    w_{112},w_{212},w_{122},w_{222}
  \bigr)^{\mathsf T}.
  \label{eq:adapted-data-vector}
\end{equation}
Introduce
\begin{equation}
  \begin{aligned}
  L(\alpha)
  &=\begin{pmatrix}
      1&0\\
      \cos\alpha&\sin\alpha
    \end{pmatrix},
  \\
  \Lambda_{\boldsymbol\alpha}
  &=L(\alpha_C)\tp L(\alpha_B)\tp L(\alpha_A).
  \end{aligned}
  \label{eq:coordinate-forward-map}
\end{equation}
The $C\tp B\tp A$ matrix order follows from the Alice-first vectorization and
does not alter the physical Hilbert-space order.  The two coordinate vectors
obey
\begin{equation}
  \boldsymbol\gamma
  =\Lambda_{\boldsymbol\alpha}\boldsymbol w,
  \qquad
  \boldsymbol w
  =K_{\boldsymbol\alpha}\boldsymbol\gamma,
  \qquad
  K_{\boldsymbol\alpha}=\Lambda_{\boldsymbol\alpha}^{-1}.
  \label{eq:coordinate-bijection}
\end{equation}
Explicitly,
\begin{equation}
  \begin{aligned}
  K_{\boldsymbol\alpha}
  &=L(\alpha_C)^{-1}\tp L(\alpha_B)^{-1}\tp L(\alpha_A)^{-1},
  \\
  L(\alpha)^{-1}
  &=\begin{pmatrix}
      1&0\\
      -\cot\alpha&\csc\alpha
    \end{pmatrix}.
  \end{aligned}
  \label{eq:coordinate-inverse-map}
\end{equation}
Thus the calibrated local measurement angles enter through an invertible
change of coordinates.

\subsection{Klein four-group symmetry and group averaging}
\label{subsec:v4-twirling}

Each transverse Pauli string $T_{ijk}$ contains one operator from each
local measurement plane. At any one site, conjugation by the longitudinal
Pauli operator $\tau_3^P$ reverses the sign of both in-plane operators
because it anticommutes with each of them. Applying this conjugation at
two sites cancels the two sign changes and leaves every $T_{ijk}$ unchanged.
The three choices of a pair of sites, together with the identity, give
the four operators labeled by $g\in V_4=\{e,a,b,c\}$:
\begin{equation}
  \begin{aligned}
  U_e&=I_A\tp I_B\tp I_C,
  &U_a&=I_A\tp\tau_3^B\tp\tau_3^C,
  \\
  U_b&=\tau_3^A\tp I_B\tp\tau_3^C,
  &U_c&=\tau_3^A\tp\tau_3^B\tp I_C.
  \end{aligned}
  \label{eq:v4-unitaries}
\end{equation}
These operators constitute a unitary representation of the Klein four-group
$V_4\cong\mathbb Z_2\times\mathbb Z_2$, realized here as the even-parity
subgroup of longitudinal Pauli strings.

The invariance of the transverse strings thus reads
\begin{equation}
  U_gT_{ijk}U_g^\dagger=T_{ijk},
  \qquad
  g\in V_4,
  \qquad
  i,j,k\in\{1,2\}.
  \label{eq:v4-transverse-invariance}
\end{equation}
If a state $\rho$ reproduces the prescribed correlations, then each of the
four states $U_g\rho U_g^\dagger$ reproduces them as well. Their uniform
mixture therefore realizes the same data and is invariant under all four
symmetry operations. This group averaging procedure, known as twirling,
acts on an operator $X$ as
\begin{equation}
  \mathcal T_{V_4}(X)
  :=\frac14\sum_{g\in V_4}U_gXU_g^\dagger.
  \label{eq:v4-twirl-main}
\end{equation}
We can thus restrict the search for a realizing state to $V_4$-invariant
states. Appendix~\ref{app:symmetry-reduction} gives the explicit calculation.

\begin{proposition}
\label{prop:v4-data-preserving-twirl}
An adapted full-correlator vector $\boldsymbol w$ is realizable if and only if
it has a $V_4$-invariant realizing state.
\end{proposition}

\begin{proof}
Let $\rho$ be any realizing state and set
\begin{equation}
  \rho_G:=\mathcal T_{V_4}(\rho).
  \label{eq:v4-twirled-state}
\end{equation}
The unitary average is positive semidefinite and has unit trace.  It is
$V_4$-invariant because left multiplication permutes the terms in the group
average.  Equation~\eqref{eq:v4-transverse-invariance} gives
$\Tr(\rho_GT_{ijk})=\Tr(\rho T_{ijk})=w_{ijk}$, so $\rho_G$ realizes the same
data.  The converse follows because a $V_4$-invariant realizing state is a
realizing state.
\end{proof}

\subsection{Symmetry sectors and measurement-visible coherences}
\label{subsec:v4-sector-coherences}

To understand the structure of a $V_4$-invariant state, consider the
product basis formed by the local $\tau_3$ eigenstates, with
$\tau_3\ket0=\ket0$ and $\tau_3\ket1=-\ket1$. For a basis vector
$\ket{x_Ax_Bx_C}$, where $x_P\in\{0,1\}$, the eigenvalue of $U_a$ is
$(-1)^{x_B+x_C}$. Flipping all three bits leaves this eigenvalue unchanged.
The same holds for $U_b$ and $U_c$. Each basis vector and its bitwise
complement therefore share all three eigenvalues.

The four pairs have distinct triples of eigenvalues. Each pair spans a
two-dimensional symmetry sector
$\mathcal H_s=\operatorname{span}\{\ket{s,0},\ket{s,1}\}$, with
$s\in\{e,a,b,c\}$. We order the basis vectors within each pair so that
Alice's bit is zero in the first vector:
\begin{equation}
  \begin{aligned}
  (\ket{e,0},\ket{e,1})&=(\ket{000},\ket{111}),
  \\
  (\ket{a,0},\ket{a,1})&=(\ket{011},\ket{100}),
  \\
  (\ket{b,0},\ket{b,1})&=(\ket{010},\ket{101}),
  \\
  (\ket{c,0},\ket{c,1})&=(\ket{001},\ket{110}).
  \end{aligned}
  \label{eq:v4-sector-basis-pairs}
\end{equation}

Within $\mathcal H_s$, the two basis vectors share the same eigenvalue
$\chi_s(g)\in\{+1,-1\}$ under each $U_g$. Thus
$U_g\ket{s,j}=\chi_s(g)\ket{s,j}$ for $j=0,1$.
The four functions $\chi_s$ are the irreducible characters of the Klein
four-group. Their values form the Walsh--Hadamard matrix
\begin{equation}
  H_4
  =\begin{array}{c|rrrr}
      &e&a&b&c\\
    \hline
    \chi_e&1&1&1&1\\
    \chi_a&1&1&-1&-1\\
    \chi_b&1&-1&1&-1\\
    \chi_c&1&-1&-1&1
  \end{array}.
  \label{eq:v4-character-table-main}
\end{equation}
The identity $U_e=I$ has eigenvalue $+1$ in every sector.
In sector $e$, all three operators $U_a$, $U_b$, and $U_c$ also have
eigenvalue $+1$. In each remaining sector, exactly one of these three
operators has eigenvalue $+1$, and its label identifies the sector.
The joint spectral projector onto $\mathcal H_s$ is
\begin{equation}
  \Pi_s
  :=\frac14\sum_{g\in V_4}\chi_s(g)U_g.
  \label{eq:v4-sector-projector-main}
\end{equation}
Character orthogonality gives
$\Pi_s\Pi_t=\delta_{st}\Pi_s$ and \mbox{$\sum_s\Pi_s=I$}.  It also yields the
sector form of the twirl,
\begin{equation}
  \mathcal T_{V_4}(\rho)
  =\sum_{s\in\{e,a,b,c\}}\Pi_s\rho\Pi_s.
  \label{eq:v4-twirl-sector-decomposition}
\end{equation}
Twirling removes the matrix elements connecting different sectors while
preserving all matrix elements within each sector. In the ordered basis
above, the resulting density matrix consists of four $2\times2$ blocks.
The two diagonal entries of each block need not be equal.

Every $T_{ijk}$ flips all three local $\tau_3$ eigenvalues.  It therefore
exchanges the two members of a bitwise-complementary basis pair while
remaining inside the same symmetry sector.  For any realizing state and its
twirl $\rho_G$, define the scaled intrasector coherence and its magnitude by
\begin{equation}
  \zeta_s
  :=8\bra{s,1}\rho_G\ket{s,0},
  \qquad
  r_s:=|\zeta_s|,
  \qquad s\in\{e,a,b,c\}.
  \label{eq:sector-coherence-definition-main}
\end{equation}
The factor of eight compensates for the normalization of the three-qubit
Pauli expansion. Expanding $\rho_G$ in the measurement-adapted local Pauli basis and taking the
off-diagonal matrix element within $\mathcal H_s$ gives
\begin{equation}
  \zeta_s
  =\sum_{i,j,k=1}^{2}w_{ijk}
  \bra{s,1}T_{ijk}\ket{s,0}.
  \label{eq:sector-coherence-from-w}
\end{equation}
Only three-body strings with a transverse factor at every site contribute to
this matrix element, and their coefficients are the transformed correlators
$w_{ijk}$.
Equivalently, in the ordered basis $(\ket{s,0},\ket{s,1})$,
\begin{equation}
  \left.
  \Pi_s\!\left(\sum_{i,j,k=1}^{2}w_{ijk}T_{ijk}\right)\!\Pi_s
  \right|_{\mathcal H_s}
  =\begin{pmatrix}0&\zeta_s^*\\ \zeta_s&0\end{pmatrix}.
  \label{eq:transverse-sector-compression-main}
\end{equation}
Thus the eight real transverse correlators determine four complex
coherences, one for each symmetry sector. They fix the off-diagonal
entries of the four $2\times2$ blocks but leave the diagonal populations
undetermined in general.

The transformation from the eight correlators to the four coherences
is an invertible character transform over $V_4$.
Appendix~\ref{app:main-proof} gives the Walsh--Hadamard formulas, phase
conventions, componentwise expressions, and party-covariance check.

\begin{figure*}[t]
  \centering
  \includegraphics[width=\textwidth]{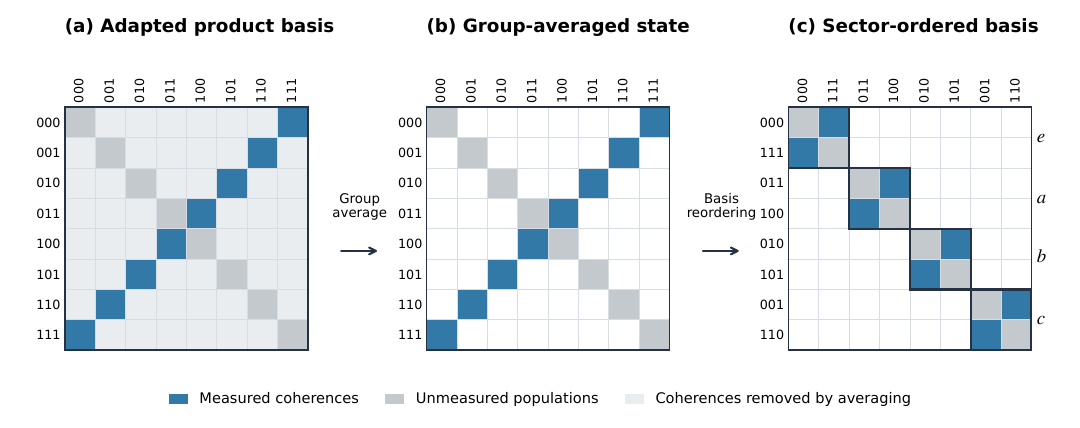}
  \caption{Matrix structure under symmetry reduction. (a) A three-qubit state
  $\rho$ written in the measurement-adapted product basis, i.e., the joint
  $\tau_3$ eigenbasis fixed by the measurements. (b) The group-averaged state
  $\rho_G=\mathcal T_{V_4}(\rho)$ of Eq.~\eqref{eq:v4-twirled-state}: only the
  diagonal and anti-diagonal entries survive, and all eight transverse
  correlators $w_{ijk}$ are unchanged. (c) The same $\rho_G$ with the basis
  reordered into the pairs of Eq.~\eqref{eq:v4-sector-basis-pairs}, which makes
  the direct-sum decomposition $\bigoplus_s\mathcal H_s$ explicit: $\rho_G$ is
  block diagonal, with one $2\times2$ block for each sector $s\in\{e,a,b,c\}$.}
  \label{fig:symmetry-reduction}
\end{figure*}

Figure~\ref{fig:symmetry-reduction} illustrates this matrix structure and
the ordering of the four symmetry sectors. It remains to determine whether
the populations can be chosen so that the resulting density matrix is
positive semidefinite and has unit trace.

\subsection{Exact fixed-measurement realizability theorem}
\label{subsec:exact-realizability-theorem}

\begin{theorem}
\label{thm:fixed-measurement-realizability}
Fix two traceless dichotomic projective qubit observables per party with
$\alpha_A,\alpha_B,\alpha_C\in(0,\pi)$.  For the eight full correlators in
Eq.~\eqref{eq:gamma-ordering}, first compute
$\boldsymbol w=K_{\boldsymbol\alpha}\boldsymbol\gamma$.
Equation~\eqref{eq:sector-coherence-from-w} then uniquely determines the four
sector coherences $\zeta_s$, with $r_s=|\zeta_s|$; explicit component formulas
are given in Appendix~\ref{app:main-proof}.  A three-qubit density operator
reproduces the prescribed correlators if and only if
\begin{equation}
  r_e+r_a+r_b+r_c\leq4.
  \label{eq:main-realizability-criterion}
\end{equation}
Whenever the inequality holds, an explicit realizing state is given below.
\end{theorem}

\begin{proof}
For necessity, start from an arbitrary realizing state $\rho$ and its
$V_4$ twirl $\rho_G$.  Define the sector population
\begin{equation}
  d_s:=4\Tr(\Pi_s\rho_G).
  \label{eq:sector-population-main}
\end{equation}
Positivity of the $2\times2$ principal block on $\mathcal H_s$ and the
arithmetic--geometric mean inequality give
\begin{align}
  \bigl|\bra{s,1}\rho_G\ket{s,0}\bigr|
  &\leq
  \sqrt{
    \bra{s,0}\rho_G\ket{s,0}
    \bra{s,1}\rho_G\ket{s,1}
  }
  \notag\\
  &\leq\frac{
    \bra{s,0}\rho_G\ket{s,0}
    +\bra{s,1}\rho_G\ket{s,1}
  }{2}.
  \label{eq:sector-amgm-main}
\end{align}
Multiplication by eight yields $r_s\leq d_s$.  Projector completeness and
normalization give
\begin{equation}
  \sum_{s\in\{e,a,b,c\}}d_s=4.
  \label{eq:sector-population-normalization-main}
\end{equation}
Therefore $r_e+r_a+r_b+r_c\leq4$ for every realizing state.

For sufficiency, it is enough to construct one realizing state.  Suppose that
$\sum_s r_s\leq4$ and choose
\begin{equation}
  d_s
  :=r_s+\frac{4-\sum_{t\in\{e,a,b,c\}}r_t}{4}.
  \label{eq:constructive-sector-populations-main}
\end{equation}
Then $d_s\geq r_s$ and $\sum_s d_s=4$.  Choose the symmetry-adapted
positive-semidefinite completion
\begin{equation}
  \left.\rho_{\mathrm{red}}\right|_{\mathcal H_s}
  =\frac18
  \begin{pmatrix}
    d_s&\zeta_s^*\\
    \zeta_s&d_s
  \end{pmatrix},
  \qquad
  \rho_{\mathrm{red}}
  =\bigoplus_{s\in\{e,a,b,c\}}
  \left.\rho_{\mathrm{red}}\right|_{\mathcal H_s}.
  \label{eq:constructive-sector-blocks-main}
\end{equation}
The subscript marks a symmetry-reduced representative, not a reduced density
matrix; Appendix~\ref{app:symmetry-reduction} gives its Pauli-coefficient and
computational-basis forms.  The eigenvalues of its sector block are
\begin{equation}
  \lambda_s^\pm=\frac{d_s\pm r_s}{8}\geq0.
  \label{eq:constructive-sector-eigenvalues-main}
\end{equation}
Moreover,
$\Tr\rho_{\mathrm{red}}=\frac14\sum_s d_s=1$.  Its off-diagonal block
entries reproduce every $\zeta_s$, and the inverse sector transform in
Eq.~\eqref{app:eq:w-from-zeta} recovers all eight $w_{ijk}$.
Equation~\eqref{eq:coordinate-bijection} then recovers the prescribed
experimental vector $\boldsymbol\gamma$.

Necessity constrains every realizing state; sufficiency constructs one
convenient realizing state.  Equal diagonal entries are chosen only in the
sufficiency construction.
\end{proof}

\subsection{Experimental-coordinate representation}
\label{subsec:experimental-coordinate-representation}

We can evaluate the magnitude of each sector coherence directly from the
measured correlations without constructing a density matrix. The real and
imaginary parts of $\zeta_s$ are two independent linear functions of the
transverse correlators $\boldsymbol w$. The sum of their squares is
therefore a quadratic form with a positive semidefinite matrix $Q_s$ of
rank two,
\begin{equation}
  r_s^2=\boldsymbol w^{\mathsf T}Q_s\boldsymbol w.
  \label{eq:sector-quadratic-representation-main}
\end{equation}
Substituting $\boldsymbol w=K_{\boldsymbol\alpha}\boldsymbol\gamma$
gives the corresponding matrix in experimental coordinates,
\begin{equation}
  F_s(\boldsymbol\alpha)
  :=K_{\boldsymbol\alpha}^{\mathsf T}Q_sK_{\boldsymbol\alpha}.
  \label{eq:pulled-back-sector-form}
\end{equation}
Consequently,
\begin{equation}
  r_s(\boldsymbol\gamma)
  =\sqrt{
    \boldsymbol\gamma^{\mathsf T}
    F_s(\boldsymbol\alpha)
    \boldsymbol\gamma
  }.
  \label{eq:sector-magnitude-experimental}
\end{equation}
Appendix~\ref{app:main-proof} gives the explicit construction of $Q_s$,
and Appendix~\ref{app:quadratic-forms} reconstructs the longitudinal
correlations of $\rho_{\mathrm{red}}$.

For mutually orthogonal local measurement pairs,
\begin{equation}
  \alpha_A=\alpha_B=\alpha_C=\frac{\pi}{2},
  \qquad
  K_{\boldsymbol\alpha}=I_8.
  \label{eq:orthogonal-setting}
\end{equation}
The experimental data then coincide with the adapted transverse coordinates.

\begin{corollary}
\label{cor:orthogonal-realizability}
For the fixed orthogonal configuration in
Eq.~\eqref{eq:orthogonal-setting}, the eight full correlators are realizable if
and only if
\begin{equation}
  \sum_{s\in\{e,a,b,c\}}
  \sqrt{\boldsymbol\gamma^{\mathsf T}Q_s\boldsymbol\gamma}
  \leq4.
  \label{eq:orthogonal-realizability-criterion}
\end{equation}
\end{corollary}

For every nondegenerate configuration, the map from $\boldsymbol\gamma$
to the four complex coherences is linear and invertible over the reals.
The sum of their magnitudes thus defines a norm on the space of full
correlators. By Theorem~\ref{thm:fixed-measurement-realizability}, the
boundary of $\mathcal Q_{\mathcal M}$ is therefore given by
\begin{equation}
  r_e(\boldsymbol\gamma)+r_a(\boldsymbol\gamma)
  +r_b(\boldsymbol\gamma)+r_c(\boldsymbol\gamma)=4.
  \label{eq:quantum-correlation-boundary}
\end{equation}
The set $\mathcal Q_{\mathcal M}$ depends on the three local measurement
angles through $K_{\boldsymbol\alpha}$. Rotating the measurement planes
at fixed angles leaves this set unchanged, although it can change the
correlations produced by a fixed source state. The inverse matrix
$K_{\boldsymbol\alpha}$ becomes ill conditioned as any
$\alpha_P$ approaches $0$ or $\pi$, although the theorem remains exact at
every nondegenerate angle.  Exactly degenerate measurement pairs require the
lower-dimensional criteria of Sec.~\ref{sec:bipartite-reductions}.

Equation~\eqref{eq:constructive-sector-blocks-main} gives one state that
reproduces the measured correlations whenever the realizability criterion
holds. Other states with different entanglement properties may reproduce
the same data. Section~\ref{sec:entanglement-hierarchy} uses the four
reconstructed coherences to test compatibility with different entanglement
classes and derive criteria for entanglement certification.

\section{Entanglement hierarchy under fixed measurements}
\label{sec:entanglement-hierarchy}

Theorem~\ref{thm:fixed-measurement-realizability} determines whether the
eight full correlators admit a quantum realization.  In a three-qubit
system, two qubits may be entangled with each other while the third
is uncorrelated with the pair.  In a mixture of such states, the
entangled pair may vary from one component to another.  We therefore
ask when the four sector coherences rule out a fully separable
realization and when they also exclude every biseparable realization,
thereby certifying genuine tripartite entanglement.

\subsection{Symmetry-sector coherences}
\label{subsec:density-coherence}
\label{subsec:entanglement-classes-compatible-correlations}

Section~\ref{sec:fixed-measurement-quantum} associates each sector with a pair
of bitwise-complementary basis states.  Each \(\zeta_s\) is the corresponding
scaled matrix element in the measurement-adapted basis.  Since the
twirl in Eq.~\eqref{eq:v4-twirl-sector-decomposition} preserves
matrix elements within each sector,
Eq.~\eqref{eq:sector-coherence-definition-main} gives
\(\zeta_s=8\braket{s,1}{\psi}\braket{\psi}{s,0}\)
for a pure state \(\ket{\psi}\).

Compare the standard GHZ state with a state in which Alice and
Bob share a Bell pair and Charlie's qubit is in the state
\(\ket{+}=(\ket0+\ket1)/\sqrt2\).
In the order \((e,a,b,c)\) of Eq.~\eqref{eq:v4-sector-basis-pairs},
their sector coherences are
\begin{equation*}
 \begin{aligned}
 (\ket{000}+\ket{111})/\sqrt2 &\ \longmapsto\ (4,0,0,0),\\
 \ket{\Phi^+}_{AB}\tp\ket{+}_C &\ \longmapsto\ (2,0,0,2),
 \end{aligned}
\end{equation*}
where \(\ket{\Phi^+}=(\ket{00}+\ket{11})/\sqrt2\).
In the second state the amplitudes of \(\ket{000},\ket{001},\ket{110}\)
and \(\ket{111}\) are all \(1/2\).  Both records saturate the bound
\(\sum_s r_s\le4\).  The GHZ state concentrates the entire sum in
one sector.  The second state distributes it equally over two.

\begin{samepage}
In the same basis, the canonical \(W\) state is
\begin{equation*}
 \ket{W}=\frac{\ket{001}+\ket{010}+\ket{100}}{\sqrt3}.
\end{equation*}
\end{samepage}
Each basis vector with a nonzero amplitude in \(\ket W\) has a
bitwise complement with zero amplitude.  Hence all four coherences
vanish.  By the invertible sector transform and
Eq.~\eqref{eq:coordinate-bijection}, the eight full correlators
also vanish.  The fully mixed product state
\(I_8/8=(I_2/2)^{\tp3}\) gives the same record.

The GHZ and \(W\) states both exhibit genuine tripartite entanglement,
yet their values of \(\sum_s r_s\) are \(4\) and \(0\) for these
measurements.  The comparison with the Bell pair suggests asking
how large the coherence in a single sector can be for a biseparable
state.

No particular sector is singled out by the entanglement class.
For example, \(\tau_1^C\) interchanges \(\ket0\) and \(\ket1\) on
Charlie's qubit in the adapted basis.  Acting on the GHZ state, it
takes the pair \((\ket{000},\ket{111})\) to
\((\ket{001},\ket{110})\), moving the coherence from \(e\) to \(c\).
Applying \(\tau_1^A\) or \(\tau_1^B\) to the original state moves
the coherence to \(a\) or \(b\), respectively.  A local phase shift
can change the phase of the coherence.  All these local unitaries
preserve the entanglement class.

We therefore compare the moduli in all four sectors.  Using the
coefficient vectors in Eqs.~\eqref{eq:sector-u-vector} and
\eqref{eq:sector-v-vector}, we express the coherences in terms of
the measured record and denote the largest modulus by \(r_{\max}\).
\begin{equation}
 \begin{aligned}
 \zeta_s(\boldsymbol\gamma)
 &=\left(
 \boldsymbol u_s^{\mathsf T}
 +i\boldsymbol v_s^{\mathsf T}\right)
 K_{\boldsymbol\alpha}\boldsymbol\gamma,\\
 r_s(\boldsymbol\gamma)
 &=\left|\zeta_s(\boldsymbol\gamma)\right|,\\
 r_{\max}(\boldsymbol\gamma)
 &:=\max_{s\in\{e,a,b,c\}}r_s(\boldsymbol\gamma).
 \end{aligned}
 \label{eq:sector-coherence-data}
\end{equation}
For the three states above, \(r_{\max}\) takes the values \(4\),
\(2\), and \(0\), respectively.  The second example explains why
the value \(2\) is significant.  In each of the two occupied
sectors the modulus is
\(8\times\tfrac12\times\tfrac12=2\).  The two factors of \(1/2\)
come from the complementary matrix elements of the Bell pair and
of Charlie's qubit.  Positivity and unit trace bound the modulus of
any such matrix element by \(1/2\).  A product state across any
bipartition therefore satisfies the same bound \(r_s\le2\) in each
sector.  Testing the largest modulus checks all four bounds at once.

For a quantum-realizable record,
Theorem~\ref{thm:fixed-measurement-realizability} gives
\begin{equation*}
 0\le r_{\max}
 \le\sum_s r_s
 \le4.
\end{equation*}
The sum determines quantum realizability.  Within the set of
quantum-realizable records, Sec.~\ref{subsec:sector-pairing}
shows that the additional condition \(r_{\max}\le2\) is necessary and
sufficient for a biseparable realization.

Within the three-qubit state space \(\mathcal D(\mathcal H)\) defined in
Sec.~\ref{sec:fixed-measurement-quantum}, fully separable states are mixtures
of tripartite product states.  Biseparable states also allow components that
are separable across any one of the cuts \(AB|C\), \(AC|B\), or \(A|BC\).
In every mixture, the probabilities satisfy \(p_i\ge0\) and
\(\sum_i p_i=1\).  The three classes relevant here are
\begin{equation}
 \begin{aligned}
 \FSP&:=\conv\{\rho_A\tp\rho_B\tp\rho_C\},\\
 \BSP&:=\conv\!\bigl\{
 \rho_{AB}\tp\rho_C,\ \rho_{AC}\tp\rho_B,\
 \rho_A\tp\rho_{BC}\bigr\},\\
 \GME&:=\mathcal D(\mathcal H)\setminus\BSP.
 \end{aligned}
 \label{eq:entanglement-state-classes}
\end{equation}
The states inside each generating set range over the indicated subsystems.
The BSP convex hull permits different bipartitions within the same mixture.
With the inclusive convention that every fully separable state is
biseparable \cite{guhneTothEntanglementDetection2009},
\begin{equation}
 \FSP\subseteq\BSP\subseteq\mathcal D(\mathcal H).
 \label{eq:entanglement-class-inclusion}
\end{equation}
The FSP and BSP classes are convex, whereas their GME complement need not be.
Pure three-qubit GME states fall into two inequivalent SLOCC classes,
represented by the GHZ and \(W\) states \cite{durThreeQubitsCan2000}.
The classification below concerns the state classes compatible with
a fixed record.

For fixed measurements \(\mathcal M\), the same correlation record can be
compatible with more than one state.  We collect the eight correlations of
a state with the linear map
\(\Gamma_{\mathcal M}:\mathcal D(\mathcal H)\to\mathbb R^8\), whose
Alice-first components are
\begin{equation*}
 [\Gamma_{\mathcal M}(\rho)]_{xyz}
 :=\Tr[\rho\,A_x\tp B_y\tp C_z],
 \qquad x,y,z\in\{1,2\}.
\end{equation*}
The inverse image of \(\boldsymbol\gamma\) contains every state that
reproduces the record.  With \(\mathcal Q_{\mathcal M}\) defined in
Sec.~\ref{sec:fixed-measurement-quantum}, introduce the compatible-state set
and the restricted FSP and BSP images
\begin{equation}
 \begin{aligned}
 \mathcal R_{\mathcal M}(\boldsymbol\gamma)
 &:=\left\{\rho\in\mathcal D(\mathcal H):
 \Gamma_{\mathcal M}(\rho)=\boldsymbol\gamma\right\},\\
 \mathcal Q_{\mathcal M}^{\FSP}
 &:=\Gamma_{\mathcal M}(\FSP),\\
 \mathcal Q_{\mathcal M}^{\BSP}
 &:=\Gamma_{\mathcal M}(\BSP).
 \end{aligned}
 \label{eq:realization-and-restricted-images}
\end{equation}
The state-space inclusion in Eq.~\eqref{eq:entanglement-class-inclusion}
immediately gives
\begin{equation*}
 \mathcal Q_{\mathcal M}^{\FSP}
 \subseteq\mathcal Q_{\mathcal M}^{\BSP}
 \subseteq\mathcal Q_{\mathcal M}.
\end{equation*}
These regions are convex because the map is linear and the underlying state
classes are convex.  For \(\mathcal C=\FSP\) or \(\BSP\), we have
\begin{equation*}
 \boldsymbol\gamma\in\mathcal Q_{\mathcal M}^{\mathcal C}
 \quad\Longleftrightarrow\quad
 \mathcal R_{\mathcal M}(\boldsymbol\gamma)\cap\mathcal C\ne\varnothing.
\end{equation*}
Membership in \(\mathcal Q_{\mathcal M}^{\mathcal C}\) means that
at least one state in \(\mathcal C\) reproduces the record.
The same record may admit realizations outside \(\mathcal C\).
In particular, \(\Gamma_{\mathcal M}(\GME)\) contains records with at least
one GME realization, whereas the set difference below contains records with
no BSP realization.  The two sets are therefore generally distinct:
\begin{equation}
 \Gamma_{\mathcal M}(\GME)
 \ne
 \mathcal Q_{\mathcal M}\setminus\mathcal Q_{\mathcal M}^{\BSP}.
 \label{eq:gme-image-versus-certification-region}
\end{equation}
A record may admit both BSP and GME realizations.  A quantum-realizable
record certifies GME precisely when it belongs to the set difference
on the right, in which case every compatible state is GME.

\subsection{Exact biseparable sector body}
\label{subsec:sector-pairing}

\begin{proposition}[Biseparable sector bound]
\label{prop:bsp-sector-bound}
If \(\rho\in\BSP\), then
\begin{equation}
 r_s\le2,
 \qquad s\in\{e,a,b,c\}.
 \label{eq:bsp-sector-bound}
\end{equation}
\end{proposition}

For a product state \(\rho_{AB}\tp\rho_C\),
Eqs.~\eqref{eq:v4-sector-basis-pairs} and
\eqref{eq:sector-coherence-definition-main} give
\(\zeta_e=8\bra{11}\rho_{AB}\ket{00}\bra1\rho_C\ket0\),
since the twirl preserves the intrasector matrix elements.
Each matrix element has modulus at most \(1/2\), as in
Sec.~\ref{subsec:density-coherence}, so \(r_e\le2\).
The same bound holds for every sector and every bipartition.
Convexity extends the bound to BSP mixtures.
Appendix~\ref{app:entanglement-proofs} gives the complete derivation.

For the same product state, \(\zeta_e\) and \(\zeta_c\) share the
\(AB\) factor.  The factors on Charlie's side are
\(\bra1\rho_C\ket0\) and \(\bra0\rho_C\ket1\), which are complex
conjugates.  Hence \(r_e=r_c\), as in the Bell-pair example of
Sec.~\ref{subsec:density-coherence}.
The same argument with
\(\bra{10}\rho_{AB}\ket{01}\) gives \(r_a=r_b\).
Permuting the parties gives the other two rows of
Table~\ref{tab:bsp-sector-pairings}, accounting for all six unordered
pairs.  When product states are mixed, phase differences can reduce
the two moduli in a pair by different amounts.

\begin{table}[t]
 \caption{Sector pairings generated by the three fixed bipartitions.}
 \label{tab:bsp-sector-pairings}
 \begin{ruledtabular}
 \begin{tabular}{cc}
 Bipartition & Paired sectors \\
 \(AB|C\) & \((e,c)\), \((a,b)\) \\
 \(AC|B\) & \((e,b)\), \((a,c)\) \\
 \(A|BC\) & \((e,a)\), \((b,c)\)
 \end{tabular}
 \end{ruledtabular}
\end{table}

Let
\(\mathcal Z_{\BSP}:=\{\boldsymbol\zeta(\rho):\rho\in\BSP\}\)
denote the BSP image in measurement-adapted sector coordinates.

Proposition~\ref{prop:bsp-sector-bound} and
Theorem~\ref{thm:fixed-measurement-realizability} give the necessary
single-sector and total-coherence constraints.  The following theorem shows that,
together, they are also sufficient for a BSP realization in the projected data
space.

\begin{theorem}[Exact biseparable body]
\label{thm:exact-bsp-sector-body}
The standing nondegeneracy assumptions are in force.  In adapted sector
coordinates, the BSP body is
\begin{equation}
 \mathcal Z_{\BSP}
 =\left\{\boldsymbol\zeta\in\mathbb C^4:
 \sum_{s\in\{e,a,b,c\}}|\zeta_s|\le4,
 \quad
 \max_s|\zeta_s|\le2
 \right\}.
 \label{eq:bsp-sector-body}
\end{equation}
Equivalently, its pullback to the experimental correlation coordinates is
\begin{equation}
 \boldsymbol\gamma\in\mathcal Q_{\mathcal M}^{\BSP}
 \quad\Longleftrightarrow\quad
 \sum_s r_s(\boldsymbol\gamma)\le4,
 \quad
 r_{\max}(\boldsymbol\gamma)\le2.
 \label{eq:bsp-condition-within-quantum-body}
\end{equation}
\end{theorem}

\begin{proof}
Necessity combines the unrestricted total-coherence constraint from
Theorem~\ref{thm:fixed-measurement-realizability} with
Proposition~\ref{prop:bsp-sector-bound}.  For sufficiency, consider any of
the six sector pairs in Table~\ref{tab:bsp-sector-pairings}. Biseparable
states can realize any two complex coherences of magnitude at most \(2\)
in the chosen pair, with the other two coherences set to zero. The phases
and magnitudes can be chosen independently. Convex mixtures of these states
over all six pairs generate the entire region in Eq.~\eqref{eq:bsp-sector-body}.
Appendix~\ref{app:entanglement-proofs} gives the arbitrary-phase states, the
modulus-polytope decomposition, and full-data recovery.  The invertible
coordinate map then pulls this sector body back to experimental coordinates,
giving Eq.~\eqref{eq:bsp-condition-within-quantum-body}.
\end{proof}

The condition \(\sum_s r_s\le4\) characterizes quantum realizability, while
\(r_{\max}\le2\) is the additional exact BSP condition.  Therefore, for
\(\boldsymbol\gamma\in\mathcal Q_{\mathcal M}\), the inequality
\(r_{\max}>2\) certifies GME exactly.

For example, the two modulus vectors \((2,0,0,2)\) and
\((8/3,2/3,2/3,0)\) both have \(\sum_s r_s=4\) and
\(\sum_s r_s^2=8\).  The first admits the biseparable realization
given in Sec.~\ref{subsec:density-coherence}.  The second has
\(r_{\max}=8/3\) and excludes every BSP realization.

\subsection{Fully separable exclusion bound}
\label{subsec:fsp-bound}

\begin{proposition}[Fully separable sector bound]
\label{prop:fsp-sector-bound}
Every \(\rho\in\FSP\) satisfies the following bound in each symmetry sector:
\begin{equation}
 r_s\le1,
 \qquad s\in\{e,a,b,c\}.
 \label{eq:fsp-sector-bound}
\end{equation}
\end{proposition}

For pure product states, the intrasector matrix elements factorize; linearity
and the triangle inequality extend the resulting bound to FSP mixtures.
Appendix~\ref{app:entanglement-proofs} gives the complete proof.

The product state \(\ket{+}^{\tp3}\) attains all four bounds
simultaneously, with \(\boldsymbol\zeta=(1,1,1,1)\).
Changing only the sign of \(\zeta_a\) gives
\begin{equation}
 \boldsymbol\zeta^\star
 :=(\zeta_e,\zeta_a,\zeta_b,\zeta_c)
 =(1,-1,1,1),
 \qquad r_{\max}=1.
 \label{eq:fsp-counterexample}
\end{equation}
All four moduli are still equal to one, so \(\sum_s r_s=4\).
Theorem~\ref{thm:fixed-measurement-realizability} therefore guarantees
a quantum realization.

The sector coherences of a pure product state satisfy
\(\zeta_e\zeta_a=\zeta_b\zeta_c\).  If an FSP mixture attains all
four bounds in Eq.~\eqref{eq:fsp-sector-bound}, its pure product
components must agree in phase in each sector.  The mixture then
obeys the same relation, as shown in
Appendix~\ref{appsubsec:fsp-counterexample}.  For
\(\boldsymbol\zeta^\star\), the two products are \(-1\) and \(1\),
respectively.  Consequently,
\begin{equation}
 \mathcal Q_{\mathcal M}^{\FSP}
 \subsetneq
 \left\{\boldsymbol\gamma\in\mathcal Q_{\mathcal M}:
 r_{\max}(\boldsymbol\gamma)\le1\right\}.
 \label{eq:fsp-strict-inclusion}
\end{equation}
Thus \(r_{\max}>1\) excludes every FSP realization.  The two records
above have identical sector moduli and \(r_{\max}=1\), yet only the
first admits an FSP realization.

\subsection{GME certification from fixed-measurement data}
\label{subsec:entanglement-certification}

Using the compatibility and certification distinction in
Sec.~\ref{subsec:entanglement-classes-compatible-correlations}, a
quantum-realizable record certifies GME exactly when
\begin{equation}
 \boldsymbol\gamma\in
 \mathcal Q_{\mathcal M}\setminus\mathcal Q_{\mathcal M}^{\BSP}
 \quad\Longleftrightarrow\quad
 \mathcal R_{\mathcal M}(\boldsymbol\gamma)\cap\BSP=\varnothing.
 \label{eq:gme-certification-compatible-state}
\end{equation}
Theorem~\ref{thm:exact-bsp-sector-body} therefore gives the exact
GME-certification region
\begin{equation}
 \mathcal Q_{\mathcal M}\setminus\mathcal Q_{\mathcal M}^{\BSP}
 =\left\{\boldsymbol\gamma\in\mathcal Q_{\mathcal M}:
 r_{\max}(\boldsymbol\gamma)>2\right\}.
 \label{eq:gme-certification-region}
\end{equation}
Within the quantum body, \(r_{\max}>2\) certifies GME exactly;
\(1<r_{\max}\le2\) excludes FSP while retaining BSP compatibility; and
\(r_{\max}\le1\) leaves FSP compatibility unresolved.

Consider the generalized GHZ state in the
measurement-adapted computational basis:
\begin{equation*}
 \begin{aligned}
 \ket{\mathrm{GHZ}_{\theta,\phi}}
 &=\cos\theta\ket{000}+e^{i\phi}\sin\theta\ket{111},\\
 0&\le\theta\le\frac{\pi}{2},\\
 (\zeta_e,\zeta_a,\zeta_b,\zeta_c)
 &=\bigl(4e^{i\phi}\sin 2\theta,0,0,0\bigr),\\
 r_{\max}&=4|\sin 2\theta|.
 \end{aligned}
\end{equation*}
Here \(\zeta_e=8\bra{111}\rho\ket{000}\).  Although the generating state is
GME for \(0<\theta<\pi/2\), its record excludes every BSP realization only
when \(|\sin 2\theta|>1/2\).  Thus
\(\pi/12<\theta<5\pi/12\) gives GME certification, with
\(r_{\max}=2\) at the two boundary angles.  The standard GHZ state at
\(\theta=\pi/4\) has \(r_{\max}=4\).

\begin{figure*}[t]
  \centering
  \includegraphics[width=\textwidth]{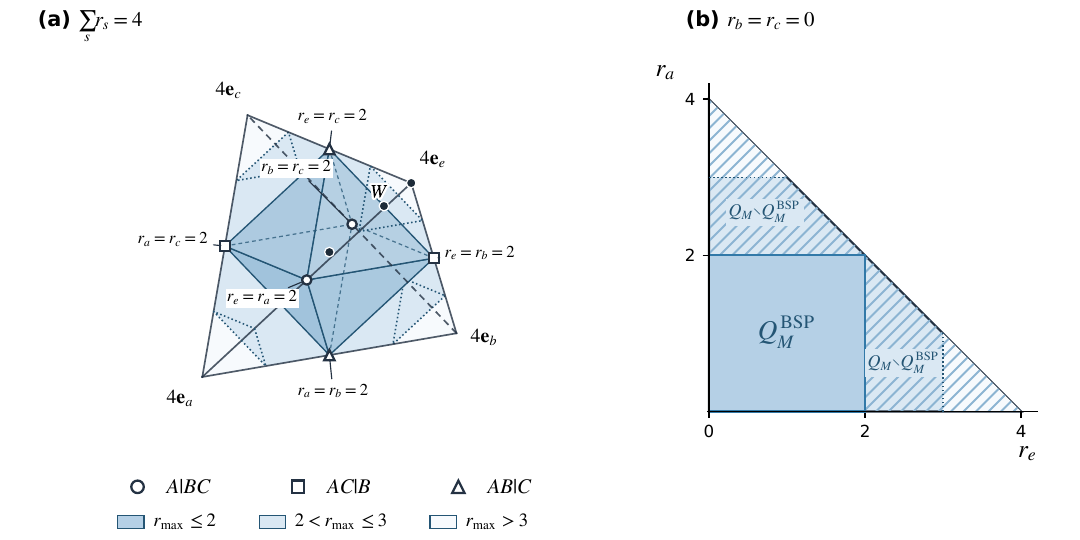}
  \caption{Realizability regions in the modulus coordinates $r_s=|\zeta_s|$;
  the phases of the sector coherences are not shown. (a) The face
  $\sum_s r_s=4$ of the modulus image of the quantum body $\mathcal Q_{\mathcal M}$, a tetrahedron
  with vertices $4\mathbf e_s$. The inner octahedron, whose vertices are the six
  edge midpoints where two moduli equal $2$, is the BSP-compatible part
  $r_{\max}\le2$; in the four corner tetrahedra $r_{\max}>2$ and GME is
  certified. Marker shapes give the bipartition that pairs the two sectors at
  each midpoint (Table~\ref{tab:bsp-sector-pairings}). Shading lightens across
  $r_{\max}=2$ and across the dotted cuts $r_s=3$; between a cut and its vertex
  no $W$-class realization exists (Proposition~\ref{prop:w-sector-bound}). Dots
  mark records from Table~\ref{tab:plane-examples}: $\ket W$ in the $YZ$ or $ZX$
  plane (labeled), $\ket{\mathrm{GHZ}^+}$ in the $XY$ plane at $4\mathbf e_e$,
  and $\ket{\mathrm{GHZ}^+}$ ($ZX$) or $\ket{000}$ ($YZ$, $ZX$) at the center.
  (b) The section $r_b=r_c=0$: the square $r_e,r_a\le2$, boundary included, is
  $\mathcal Q_{\mathcal M}^{\BSP}$, and the two hatched triangles form
  $\mathcal Q_{\mathcal M}\setminus\mathcal Q_{\mathcal M}^{\BSP}$, where GME is
  certified; the dotted lines are $r_e=3$ and $r_a=3$. The regions are the same
  for every nondegenerate configuration $\mathcal M$
  (Lemma~\ref{lem:basis-covariance}); the point representing a given source
  state is not.}
  \label{fig:realizability-geometry}
\end{figure*}

Figure~\ref{fig:realizability-geometry} shows two sections of these regions
in modulus coordinates $r_s=|\zeta_s|$.

\begin{corollary}[\hspace{-0.25em}\footnotesize Orthogonal Mermin--Svetlichny relations]
\label{cor:mermin-svetlichny-orthogonal}
Assume the orthogonal configuration of Eq.~\eqref{eq:orthogonal-setting}, so
that \(K_{\boldsymbol\alpha}=I_8\) and \(\boldsymbol w=\boldsymbol\gamma\).
Define the two orthogonal Mermin correlator combinations
\begin{equation}
 \begin{aligned}
 M_3&:=\gamma_{111}-\gamma_{122}-\gamma_{212}-\gamma_{221},\\
 M_3^{\perp}&:=\gamma_{211}+\gamma_{121}+\gamma_{112}-\gamma_{222},
 \end{aligned}
 \label{eq:mermin-pair-orthogonal}
\end{equation}
and set \(S_3:=M_3+M_3^{\perp}\), which is Svetlichny's combination
\cite{svetlichnyDistinguishingThreebodyTwobody1987c} with settings \(1\) and
\(2\) as the unprimed and primed observables.  Then
\begin{equation}
 \zeta_e=M_3+iM_3^{\perp},
 \qquad
 r_e^2=M_3^2+\bigl(M_3^{\perp}\bigr)^2,
 \label{eq:mermin-sector-identity}
\end{equation}
and consequently
\begin{equation}
 \begin{aligned}
 \boldsymbol\gamma\in\mathcal Q_{\mathcal M}^{\FSP}
 &\Longrightarrow M_3^2+\bigl(M_3^{\perp}\bigr)^2\le1,\\
 \boldsymbol\gamma\in\mathcal Q_{\mathcal M}^{\BSP}
 &\Longrightarrow M_3^2+\bigl(M_3^{\perp}\bigr)^2\le4,\\
 \boldsymbol\gamma\in\mathcal Q_{\mathcal M}
 &\Longrightarrow M_3^2+\bigl(M_3^{\perp}\bigr)^2\le16.
 \end{aligned}
 \label{eq:mermin-class-bounds}
\end{equation}
If \(\boldsymbol\gamma\in\mathcal Q_{\mathcal M}\) and
\(M_3^2+(M_3^{\perp})^2>4\), then
\(\boldsymbol\gamma\notin\mathcal Q_{\mathcal M}^{\BSP}\), so the record
certifies genuine multipartite entanglement.  In particular, for
\(\boldsymbol\gamma\in\mathcal Q_{\mathcal M}\), either of the linear
conditions
\begin{equation}
 |M_3|>2
 \qquad\text{or}\qquad
 |S_3|>2\sqrt2
 \label{eq:mermin-linear-sufficient}
\end{equation}
is sufficient for GME certification.
\end{corollary}

\begin{proof}
The trivial character projector of \(V_4\) is
\begin{equation}
 \Pi_e=\frac14\sum_{g\in V_4}U_g
 =\ketbra{000}{000}+\ketbra{111}{111}.
 \label{eq:trivial-character-projector}
\end{equation}
Right multiplication by \(\Pi_e\) averages the two permutation-symmetric
transverse representatives over their \(V_4\) orbits, so the even orbit in
Eq.~\eqref{app:eq:T111-even-orbit} and the odd orbit in
Eq.~\eqref{app:eq:T222-odd-orbit} give
\begin{equation}
 \begin{aligned}
 4T_{111}\Pi_e&=T_{111}-T_{122}-T_{212}-T_{221},\\
 -4T_{222}\Pi_e&=T_{211}+T_{121}+T_{112}-T_{222}.
 \end{aligned}
 \label{eq:mermin-orbit-projection}
\end{equation}
Let \(\rho_G\) be the \(V_4\)-invariant realizing state supplied by
Proposition~\ref{prop:v4-data-preserving-twirl}.  Taking expectation values in
\(\rho_G\) and using \(\Tr(\rho_GT_{ijk})=w_{ijk}=\gamma_{ijk}\) turns the two
lines of Eq.~\eqref{eq:mermin-orbit-projection} into \(M_3\) and
\(M_3^{\perp}\).  Since \(\Pi_e\) projects onto the span of \(\ket{000}\) and
\(\ket{111}\), while \(T_{111}\) and \(T_{222}\) exchange these two vectors,
the same expectation values equal
\(8\operatorname{Re}\bra{111}\rho_G\ket{000}\) and
\(8\operatorname{Im}\bra{111}\rho_G\ket{000}\).  With
\(\zeta_e=8\bra{111}\rho_G\ket{000}\) this gives
\(M_3=\operatorname{Re}\zeta_e\) and \(M_3^{\perp}=\operatorname{Im}\zeta_e\),
which is Eq.~\eqref{eq:mermin-sector-identity}.

The three class bounds follow from \(r_e\le r_{\max}\) together with
Proposition~\ref{prop:fsp-sector-bound},
Proposition~\ref{prop:bsp-sector-bound}, and
Theorem~\ref{thm:fixed-measurement-realizability}, the last of which gives
\(r_e\le\sum_sr_s\le4\).  If \(M_3^2+(M_3^{\perp})^2>4\), then \(r_e>2\), so
\(r_{\max}>2\), and Theorem~\ref{thm:exact-bsp-sector-body} together with
Table~\ref{tab:rmax-entanglement-conclusions} excludes every biseparable
realization.  Finally \(|M_3|=|\operatorname{Re}\zeta_e|\le r_e\), while the
Cauchy--Schwarz inequality gives
\(|S_3|=|\operatorname{Re}\zeta_e+\operatorname{Im}\zeta_e|\le\sqrt2\,r_e\);
each condition in Eq.~\eqref{eq:mermin-linear-sufficient} therefore forces
\(r_e>2\).  The remaining three character projectors give the corresponding
sign-relabelled Mermin pairs for the \(a\), \(b\), and \(c\) sectors.
\end{proof}

For arbitrary local spin directions, Uffink~\cite{uffinkQuadraticBellInequalities2002}
obtained a biseparable bound of \(8\) on the sum of squares in
Eq.~\eqref{eq:mermin-sector-identity}.  His two Mermin combinations
are \(M_3^\perp\) and \(-M_3\) in our convention.  For
\(\rho_{AB}\tp\rho_C\), he factored the sum into a two-qubit term bounded by \(4\) and a
single-qubit term \(\langle C_1\rangle^2+\langle C_2\rangle^2\)
bounded by \(2\).  With orthogonal measurements the two local
expectations are components of Charlie's Bloch vector, so their
squares sum to at most \(1\).  The resulting bound
of \(4\) holds for each bipartition and extends to BSP mixtures by
convexity.  Seevinck and Uffink~\cite{seevinckPartialSeparabilityEntanglement2008}
give the three bounds in Eq.~\eqref{eq:mermin-class-bounds} explicitly
for orthogonal spin measurements on three qubits.

The linear tests in Eq.~\eqref{eq:mermin-linear-sufficient} follow
by projecting the disk \(r_e\le2\) in the \((M_3,M_3^\perp)\) plane.
Projection onto the \(M_3\) axis gives
the sharp biseparable bound \(|M_3|\le2\) of T\'oth, G\"uhne,
Seevinck, and Uffink~\cite{tothAddendumSufficientConditions2005}.
This coincides with the local bound of the Mermin inequality.
For arbitrary dichotomic observables, the biseparable bound on
\(|M_3|\) is \(2\sqrt2\)~\cite{seevinckSufficientConditionsThreeparticle2002}.
Projection onto the diagonal bounds \(|S_3|/\sqrt2\) by \(2\).
Thus \(2\sqrt2\) bounds \(|S_3|\) for the orthogonal settings,
whereas Svetlichny's hybrid-local bound is \(4\)~\cite{svetlichnyDistinguishingThreebodyTwobody1987c}.

For the generalized GHZ state above with \(\theta=\pi/8\) and
\(\phi=-\pi/4\), we have \(M_3=2\), \(M_3^\perp=-2\), and \(S_3=0\).
Neither linear condition in Eq.~\eqref{eq:mermin-linear-sufficient}
is met.  The sum of squares \(r_e^2=8\) saturates Uffink's general
bound but exceeds the orthogonal biseparable bound of \(4\), so
Eq.~\eqref{eq:mermin-class-bounds} certifies GME.

A record can also certify GME through a different sector.  For
\((\ket{011}+\ket{100})/\sqrt2\), both \(M_3\) and \(S_3\) vanish,
although \(r_a=4\).  Within the quantum body,
Theorem~\ref{thm:exact-bsp-sector-body} shows that the four bounds
\(r_s\le2\) are jointly necessary and sufficient for a single
biseparable state to reproduce all eight correlators.  The exact
criterion for GME certification is therefore \(r_{\max}>2\).

\subsection{Measurement planes and the \texorpdfstring{\(W\)}{W} class}
\label{subsec:measurement-planes}

The examples in Sec.~\ref{subsec:density-coherence} fix the source
states in the measurement-adapted basis.
For a source state fixed in the laboratory, the sector coherences depend on
\(\mathcal M\) only through the measurement-adapted local Pauli bases.  For
two nondegenerate configurations \(\mathcal M\) and \(\mathcal M'\), both
bases obey \(\tau_1^P\tau_2^P=i\tau_3^P\), so there are local unitaries
\(V_P\) with \(\tau_k'^{P}=V_P\tau_k^PV_P^\dagger\) for \(k=1,2,3\).  Primes
denote quantities defined with \(\mathcal M'\).

\begin{lemma}[Change of adapted basis]
\label{lem:basis-covariance}
Let \(V=V_A\tp V_B\tp V_C\).  For every three-qubit state \(\rho\) and every
\(s\in\{e,a,b,c\}\),
\begin{equation}
 \mathcal T_{V_4}'(\rho)=V\,\mathcal T_{V_4}\bigl(V^\dagger\rho V\bigr)V^\dagger,
 \qquad
 \zeta_s'(\rho)=\zeta_s\bigl(V^\dagger\rho V\bigr).
 \label{eq:basis-covariance}
\end{equation}
\end{lemma}

Appendix~\ref{app:basis-covariance} gives the proof.  Because \(V\) is
local, it preserves \(\FSP\), \(\BSP\), and \(\GME\).  The regions of
Fig.~\ref{fig:realizability-geometry}, drawn in adapted sector coordinates,
are therefore the same for every nondegenerate configuration, and only the point of a fixed source state
moves.  A rotation about \(\tau_3^P\) changes only the phases of the
\(\zeta_s\), and reversing \(\tau_3^P\) permutes the sectors in pairs.  Up to
this relabeling, the moduli \(r_s\) depend on \(\mathcal M\) only through
the three measurement planes.

For a plane common to all parties, the Clifford unitary
\(D=\tfrac12[I-i(X+Y+Z)]\) conjugates \(X\to Y\to Z\to X\).  It maps the
adapted basis \((\tau_1,\tau_2,\tau_3)=(X,Y,Z)\) of the \(XY\) plane to
\((Y,Z,X)\), and \(D^2\) maps it to \((Z,X,Y)\).  By
Lemma~\ref{lem:basis-covariance}, the group averages for the \(XY\),
\(YZ\), and \(ZX\) planes are one \(V_4\) twirl conjugated by
\(D^{\tp3}\) or \((D^2)^{\tp3}\).  Table~\ref{tab:plane-examples} lists the
resulting records.  Its \(XY\) column reproduces the GHZ and \(W\)
examples of Sec.~\ref{subsec:density-coherence}.  The
GHZ and \(W\) examples show that whether all eight three-body correlators
vanish depends on the orientation of the measurement planes relative to
the source state.

\begin{table}[b]
 \caption{Records \((r_e,r_a,r_b,r_c)\) of laboratory-fixed source states
 measured in a plane common to all parties, with adapted bases
 \((\tau_1,\tau_2,\tau_3)=(X,Y,Z)\), \((Y,Z,X)\), and \((Z,X,Y)\);
 \(\ket{\mathrm{GHZ}^+}=(\ket{000}+\ket{111})/\sqrt2\).}
 \label{tab:plane-examples}
 \small
 \setlength{\tabcolsep}{3pt}
 \begin{ruledtabular}
 \begin{tabular}{@{}l c c c@{}}
 State & \(XY\) & \(YZ\) & \(ZX\) \\
 \(\ket{\mathrm{GHZ}^+}\) & \((4,0,0,0)\) & \((0,0,0,0)\) & \((1,1,1,1)\) \\
 \(\ket{W}\) & \((0,0,0,0)\) & \((3,\tfrac13,\tfrac13,\tfrac13)\) & \((3,\tfrac13,\tfrac13,\tfrac13)\) \\
 \(\ket{000}\) & \((0,0,0,0)\) & \((1,1,1,1)\) & \((1,1,1,1)\)
 \end{tabular}
 \end{ruledtabular}
\end{table}

For \(\ket W\) in the \(YZ\) plane, \(\tau_3=X\), and the adapted basis is
\(\ket\pm\) up to phases.  Let \(\ket{s,0}=\ket x\) and
\(\sigma_P=(-1)^{x_P}\).  The two amplitudes of \(\ket W\) in sector \(s\)
have modulus \(|\sigma_A+\sigma_B+\sigma_C|/(2\sqrt6)\), so
Eq.~\eqref{eq:sector-coherence-definition-main} gives
\begin{equation}
 r_s=\tfrac13(\sigma_A+\sigma_B+\sigma_C)^2,
 \qquad
 (r_e,r_a,r_b,r_c)=\bigl(3,\tfrac13,\tfrac13,\tfrac13\bigr).
 \label{eq:w-yz-record}
\end{equation}
The record certifies GME, although the same state gives \(r_{\max}=0\) in
the \(XY\) plane.  For \(\ket W\), every common plane containing \(Z\)
gives \(r_{\max}=3\), whereas different such planes can lower \(r_{\max}\)
to \(4/3\) (Appendix~\ref{app:basis-covariance}).

Pure three-qubit states with vanishing three-tangle are product,
biseparable, or SLOCC equivalent to \(\ket W\) \cite{coffmanDistributedEntanglement2000,durThreeQubitsCan2000}.
Their convex hull \(\mathcal W\) is the mixed-state \(W\) class
\cite{acinClassificationMixedThreequbit2001b}, and
\(\BSP\subseteq\mathcal W\).  We write
\(\mathcal Q_{\mathcal M}^{\mathcal W}:=\Gamma_{\mathcal M}(\mathcal W)\).

\begin{proposition}[\(W\)-class sector bound]
\label{prop:w-sector-bound}
If \(\rho\in\mathcal W\), then \(r_s\le3\) for every
\(s\in\{e,a,b,c\}\) and every nondegenerate configuration.  The value \(3\)
is attained by \(\ket W\) in a common plane containing \(Z\).
\end{proposition}

Each \(r_s\) is at most four times the fidelity of \(\rho\) with a state
locally unitarily equivalent to \(\ket{\mathrm{GHZ}^+}\), and this fidelity
is at most \(3/4\) on \(\mathcal W\)
\cite{acinClassificationMixedThreequbit2001b}.  The bound is necessary but
not sufficient: a record with moduli \((3,1,0,0)\) obeys it but has no
\(W\)-class realization.  Appendix~\ref{app:basis-covariance} proves both statements.
Hence
\begin{equation}
 \mathcal Q_{\mathcal M}^{\mathcal W}
 \subsetneq
 \left\{\boldsymbol\gamma\in\mathcal Q_{\mathcal M}:
 r_{\max}(\boldsymbol\gamma)\le3\right\},
 \label{eq:w-class-outer-bound}
\end{equation}
and \(r_{\max}>3\) excludes every \(W\)-class realization.

Table~\ref{tab:rmax-entanglement-conclusions} summarizes the consequences for
\(\boldsymbol\gamma\in\mathcal Q_{\mathcal M}\).
\begin{table*}[t]
 \caption{Conclusions for \(\boldsymbol\gamma\in\mathcal Q_{\mathcal M}\)
 in the nondegenerate fixed-measurement setting.  \emph{Yes} means that at
 least one realization of the indicated class exists.  \(\mathcal W\) is the
 mixed-state \(W\) class of Sec.~\ref{subsec:measurement-planes}, which
 contains \(\BSP\); the mixed-state GHZ class is all of
 \(\mathcal D(\mathcal H)\) \cite{acinClassificationMixedThreequbit2001b}.}
 \label{tab:rmax-entanglement-conclusions}
 \small
 \begin{ruledtabular}
 \begin{tabular}{@{}l c c c p{0.43\textwidth}@{}}
 Range & FSP? & BSP? & \(\mathcal W\)? & Exact conclusion \\
 \(0\le r_{\max}\le1\) & Undetermined & Yes & Yes & FSP compatibility is not decided by \(r_{\max}\) alone \\
 \(1<r_{\max}\le2\) & No & Yes & Yes & FSP realizations are excluded; a BSP realization exists \\
 \(2<r_{\max}\le3\) & No & No & Undetermined & BSP excluded; GME certified \\
 \(3<r_{\max}\le4\) & No & No & No & BSP and \(\mathcal W\) excluded; every pure-state decomposition of every realization contains a GHZ-type vector
 \end{tabular}
 \end{ruledtabular}
\end{table*}

These conclusions apply to three qubits, two fixed traceless dichotomic
projective observables per party, nondegenerate local pairs, and the eight
three-body full correlations only.  This section has given an FSP exclusion
bound, the exact BSP-compatible region, and a necessary condition for
\(W\)-class compatibility.  We next ask when a single product state
across a prescribed bipartition can reproduce the same record.

% Section IV.  Second discussion draft, 27 December 2026.
% Read together with the accompanying Appendix G.
\section{Full-correlation reductions and degenerate measurement geometries}
\label{sec:bipartite-reductions}

We retain three qubits, two fixed traceless dichotomic projective
observables per party, and three-body full correlators only.
Two distinct reductions occur.  Even for nondegenerate local
measurement pairs, the two settings of one party may give linearly
dependent correlation slices.  In this case the reduction is a
property of the recorded data.  If the two observables themselves
are linearly dependent, the measurement geometry imposes the same
relation between the slices for every state.

\subsection{Slice representation and mode unfolding}
\label{subsec:slice-decomposition}

Suppose first that \(\alpha_A,\alpha_B,\alpha_C\in(0,\pi)\).
For each fixed Charlie setting \(z\), arrange the four experimental
full correlators in a \(2\times2\) matrix \(R_z\), with Alice's
setting \(x\) labeling the rows and Bob's setting \(y\) the columns.
Thus \((R_z)_{xy}=\gamma_{xyz}\).  In the Alice-first order of
Eq.~\eqref{eq:gamma-ordering}, define
\begin{equation}
 \begin{gathered}
 \Gamma^{(z)}:=(\gamma_{11z},\gamma_{21z},\gamma_{12z},\gamma_{22z})^{\mathsf T},
 \qquad z=1,2,\\
 G_C:=\begin{pmatrix}\Gamma^{(1)}&\Gamma^{(2)}\end{pmatrix}.
 \end{gathered}
 \label{eq:charlie-mode-unfolding}
\end{equation}
The two columns of the mode-\(C\) unfolding \(G_C\) thus contain
the same data as the two experimental slices.

For an \(AB|C\)-product state, each slice is the correlation table
of the same two-qubit state multiplied by Charlie's expectation
value for the chosen setting.  Such a record necessarily belongs
to the Charlie-mode rank-at-most-one data cone
\begin{equation}
 \mathcal K_C^{(1)}:=\{\boldsymbol\gamma:\rank G_C\leq1\}.
 \label{eq:rank-one-data-cone}
\end{equation}
This condition expresses linear dependence of the two slices.
Either slice may itself have rank two.  We now ask whether every
quantum-realizable record in this cone admits an \(AB|C\)-product
realization.

\subsection{General data-induced bipartite reduction}
\label{subsec:bipartite-criterion-reduction}

To answer this question, we first determine which two-qubit
table to test.  Multiplying the entries of a candidate table
by a positive factor and dividing Charlie's two expectations by
the same factor leaves both experimental slices unchanged.
The two expectations, however, must be attainable in a single
qubit state for Charlie's fixed measurement directions.

For each party \(P\), the scalar products of the two calibrated
directions form the Gram matrix
\begin{equation}
 H_P:=\begin{pmatrix}
 1&\cos\alpha_P\\ \cos\alpha_P&1
 \end{pmatrix},\qquad P\in\{A,B,C\}.
 \label{eq:local-gram-reduction}
\end{equation}
Let \(q=(q_1,q_2)^{\mathsf T}\) denote the expectations of \(C_1,C_2\)
in a candidate single-qubit state for Charlie.  By
Eq.~\eqref{eq:adapted-local-frames}, the allowed pairs fill the ellipse
\begin{equation}
 q^{\mathsf T}H_C^{-1}q
 =q_1^2+\frac{(q_2-\cos\alpha_C\,q_1)^2}{\sin^2\alpha_C}
 \leq1 .
 \label{eq:charlie-expectation-ellipse}
\end{equation}
The two terms are the squared components of the Bloch vector
in Charlie's measurement plane.  Equality holds for a pure state
whose Bloch vector lies in this plane.

For a nonzero record in the cone, choose any pair of settings
\(x,y\) for which the two values do not both vanish.  The point \((\gamma_{xy1},\gamma_{xy2})\) and the
origin determine a line.  All four pairs lie on this line.
Choosing either intersection with the ellipse boundary fixes the
scale of Charlie's expectations.  This choice entails no loss of
generality.  Moving a nonzero interior pair to the boundary along the same ray
reduces all four entries of the required two-qubit table by a
common factor, which can be achieved by mixing the two-qubit
state with the maximally mixed state.

With this normalization, the following theorem reduces the
three-qubit realizability problem to a two-qubit test and
supplies an \(AB|C\)-product realization for every compatible
record in the cone.

\begin{theorem}
\label{thm:bipartite-reduction}
\textnormal{\textbf{(Charlie-mode rank-at-most-one reduction)}}
Assume that all three local measurement pairs are nondegenerate
and that \(\boldsymbol\gamma\in\mathcal K_C^{(1)}\).
Write the two experimental slices as multiples of a common
real \(2\times2\) table \(T\), with Charlie's expectations on the
boundary of Eq.~\eqref{eq:charlie-expectation-ellipse},
\begin{equation}
 R_z=q_zT,\qquad z=1,2,\qquad q^{\mathsf T}H_C^{-1}q=1 .
 \label{eq:raw-slice-factorization}
\end{equation}
For nonzero data this fixes \(q\) and \(T\) up to a simultaneous
change of sign.  For zero data take \(T=0\) and any boundary point.
Then the following statements are equivalent.
\begin{enumerate}
 \item There exists a three-qubit state reproducing the eight recorded full
 correlators under the prescribed observables.
 \item The reduced table \(T\) and the local Gram matrices of
 Alice and Bob form a positive semidefinite matrix,
 \begin{equation}
  \begin{pmatrix}H_A&T\\T^{\mathsf T}&H_B\end{pmatrix}\succeq0 .
  \label{eq:ab-gram-test}
 \end{equation}
 \item The same eight correlators can be reproduced by a product
 state \(\sigma_{AB}\tp\varrho_C\) under the same observables,
 with Charlie's qubit in a pure state.
\end{enumerate}
\end{theorem}

\begin{proof}
Assume (1).  Consider the spin component along the Bloch vector
of the pure state selected by \(q\).  Since this vector lies in Charlie's
measurement plane, the spin component is a linear combination of \(C_1\) and \(C_2\).  Its expectation in the selected
state is one.
By Eq.~\eqref{eq:raw-slice-factorization}, the same linear
combination of the two recorded slices therefore gives \(T\).

Condition on the two outcomes of this spin component in the
realizing three-qubit state.  For the negative outcome, rotate
Alice's qubit by \(\pi\) about the normal to her measurement
plane.  This reverses both Alice observables and absorbs the
minus sign of Charlie's outcome.  Averaging the corrected states
with their outcome probabilities gives a two-qubit state with
correlation table \(T\).

For this state the expectation of the square of any real linear
combination of Alice's and Bob's four observables is nonnegative.
The local anticommutation relations give the diagonal blocks of
Eq.~\eqref{eq:ab-gram-test}, and the cross terms give \(T\).
This proves (2).

Conversely, for any \(T\) satisfying Eq.~\eqref{eq:ab-gram-test},
Appendix~\ref{app:degenerate-limits} constructs a two-qubit state
with precisely this table.  Taking its product with Charlie's
pure state gives both slices in Eq.~\eqref{eq:raw-slice-factorization}
and proves (3).  The implication
\emph{(3)\(\Longrightarrow\)(1)} is immediate.
\end{proof}

The two-qubit test in Eq.~\eqref{eq:ab-gram-test} agrees with
the fixed-observable criterion of Nogami and
Lee~\cite{nogamiNecessarySufficientCondition2025}.
Appendix~\ref{app:degenerate-limits} also derives this equivalence
and relates the reduction to the sector criterion of
Theorem~\ref{thm:fixed-measurement-realizability}.

\subsection{Data reduction versus state factorization}
\label{subsec:data-vs-factorization}

Within \(\mathcal K_C^{(1)}\), the full-correlation records of
arbitrary three-qubit states, biseparable states, and
\(AB|C\)-product states thus coincide.  In particular, every
quantum-realizable record in the cone satisfies \(r_{\max}\leq2\)
by Proposition~\ref{prop:bsp-sector-bound}.

This equality concerns the recorded full correlators alone.
The state \(\sigma_{AB}\) may contain entanglement between Alice
and Bob, and the compatible-state set may also contain GME
states.  Theorem~\ref{thm:bipartite-reduction} makes no claim
that the unknown original state factorizes.  The other
bipartitions follow by simultaneously permuting the party
labels and the corresponding data indices.

\subsection{Aligned-slice reduction}
\label{subsec:embedded-bipartite-body}

A nonzero first slice generally requires rescaling before
one applies the two-qubit test.  No rescaling is needed when
Charlie's Bloch vector in the product realization can be chosen
along his first measurement direction.

\begin{corollary}
\label{cor:canonical-bipartite-reduction}
\textnormal{\textbf{(Aligned slices)}}
Suppose that all three local measurement pairs are nondegenerate
and that the two experimental slices satisfy
\begin{equation}
 R_2=\cos\alpha_C\,R_1 .
 \label{eq:aligned-slice-reduction}
\end{equation}
Then \(\boldsymbol\gamma\in\mathcal Q_{\mathcal M}\) if and only if
\(R_1\) is a two-qubit correlation table realizable under Alice's
and Bob's fixed observables.  In this case \(\varrho_C\) may be
chosen as the \(+1\)-eigenstate of \(C_1\).
\end{corollary}

\begin{proof}
In the \(+1\)-eigenstate of \(C_1\), Charlie's first expectation
is one and his second is the cosine of the angle between the
two directions.  Equation~\eqref{eq:raw-slice-factorization}
therefore holds with \(T=R_1\), and the assertion follows from
Theorem~\ref{thm:bipartite-reduction}.
\end{proof}

\subsection{Degenerate measurement geometries}
\label{subsec:degenerate-hierarchy}

The relation in Eq.~\eqref{eq:aligned-slice-reduction} selects
particular records for a nondegenerate pair.  At \(\alpha_P=0\)
or \(\pi\), the observables themselves satisfy \(P_2=s_PP_1\),
where \(s_P=+1\) or \(-1\), respectively.  At each such site,
replacing setting 1 by setting 2 must multiply every affected
correlator by \(s_P\).  Table~\ref{tab:degenerate-hierarchy}
summarizes the reductions after imposing these relations.

\begin{table}[tb]
 \caption{Independent full correlators and reduced conditions after
 imposing the measurement-consistency relations.}
 \label{tab:degenerate-hierarchy}
 \begingroup
 \setlength{\tabcolsep}{4pt}
 \begin{ruledtabular}
 \begin{tabular}{ccl}
 \shortstack{Degenerate\\pairs} &
 \shortstack{Independent\\data} & Reduced condition\\
 \hline
 0&8&Tripartite quantum condition\\
 1&4&Two-party quantum condition\\
 2&2&Single-qubit Bloch ellipse\\
 3&1&Scalar interval \(|g|\leq1\)
 \end{tabular}
 \end{ruledtabular}
 \endgroup
\end{table}

If only Charlie's pair is degenerate, his second slice is fixed
by the first.  Conditioning on \(C_1\) as in the proof of
Theorem~\ref{thm:bipartite-reduction} leaves a two-qubit table
\(R_1\).  Thus one applies Eq.~\eqref{eq:ab-gram-test} directly
to \(R_1\).  Conversely, a two-qubit realization tensored with a
\(+1\)-eigenstate of \(C_1\) gives both required slices.

If Bob's and Charlie's pairs are both degenerate, only
\(\gamma_{111}\) and \(\gamma_{211}\) remain independent.
For nondegenerate Alice settings these two numbers must lie
in Alice's single-qubit ellipse, obtained from
Eq.~\eqref{eq:charlie-expectation-ellipse} by replacing Charlie
with Alice.  This condition is also sufficient.  If all three
pairs are degenerate, the only remaining requirement is that
\(\gamma_{111}\) lie in \([-1,1]\).
Appendix~\ref{app:degenerate-limits} gives the constructions
for all party placements and signs.

\subsection{Singular-limit interpretation}
\label{subsec:singular-limit-interpretation}

As Charlie's two directions become parallel or antiparallel,
the two experimental slices approach equality up to a sign.
Their endpoint values leave the correlations transverse to
Charlie's first direction undetermined.  Since \(H_C\) is then
singular, one must first impose the measurement-consistency
relations and apply the lower-party test to the remaining data.
Appendices~\ref{app:degenerate-limits} and~\ref{app:numerical-methods}
give the limiting analysis and numerical cross-checks, respectively.

\section{Discussion and outlook}
\label{sec:discussion}

In this paper, we considered the quantum realizability of the eight three-body
full correlators generated by two fixed traceless dichotomic projective
observables at each site.  For nondegenerate local measurement pairs, we
obtained a necessary and sufficient condition for the existence of a compatible
three-qubit state.  We also constructed such a state whenever the condition is
satisfied.  An exact characterization of biseparable compatibility then yields
an exact criterion for GME certification within the quantum-realizable set.

The calibrated measurement geometry remains explicit throughout these results.
Within the quantum-realizable set, conditions on the sector moduli partly
distinguish the entanglement classes of the compatible states: a single-sector
bound excludes fully separable realizations, and the exact biseparable body
separates biseparable compatibility from GME certification.  For orthogonal
local measurement pairs, the Mermin and Svetlichny bounds follow as linear
projections of this body; they give simpler sufficient tests for GME but are
strictly weaker than the exact criterion.  To resolve structure inside the GME
region, we related different measurement planes.  A change of planes acts on
the source state as a local unitary, so the group averages of all
nondegenerate configurations are conjugates of a single \(V_4\) twirl.  On this
basis, a single sector bound, valid in every configuration, excludes the
mixed-state \(W\) class whenever a record exceeds it.

Section~\ref{sec:bipartite-reductions} shows that whenever the two
correlation slices associated with one party are linearly dependent,
a quantum-realizable record admits a product realization across the
corresponding bipartition.  Such a record cannot certify GME, even
when all three measurement pairs are nondegenerate.  Parallel or
antiparallel measurement directions at one site force this dependence
for every state.

These results concern only the eight three-body full correlators under the
assumed fixed three-qubit measurement model.  With two dichotomic settings per
party, the complete behavior also contains six one-body and twelve two-body
correlators.  The record leaves these marginals unspecified, so its
compatible-state set generally contains states from different entanglement
classes.  Each conclusion therefore refers to this whole set: biseparable
compatibility asserts that one biseparable realization exists, whereas GME
certification asserts that every realization is GME.  The criteria are
compatibility tests; they neither reconstruct the source state nor decide
whether a complete behavior, marginals included, is realizable.  Adding
consistent marginal data can only shrink the compatible-state set.  Exclusions
and GME certifications therefore remain valid, whereas an existence statement
such as biseparable compatibility may fail.  For the complete behavior, the
marginal constraints can be added to the state-space semidefinite program, but
an analytic criterion in measured coordinates remains open.

Several substantive questions nevertheless remain open within the tripartite
setting.  The fully separable single-sector bound is tight as an exclusion
threshold but is not a necessary and sufficient membership criterion.  The Mermin and Svetlichny relations bound separable and biseparable
records under the prescribed qubit measurements, whereas the Bell-local and
Svetlichny hybrid-local sets are defined without assumptions on the measurement
devices.  Which records in \(\mathcal Q_{\mathcal M}\) admit local or
hybrid-local models, and how these regions meet the FSP, BSP, and GME regions,
is not determined here.

A natural direction for future research is to extend the present analysis
to \(N\)-qubit systems with two fixed measurement settings per party.
The symmetry-based approach developed here may provide a starting point
for deriving quantum realizability conditions in this more general setting.
A further challenge is to determine how the full correlators constrain
the richer entanglement structure of multipartite systems and whether
exact criteria for genuine multipartite entanglement can be obtained.

As another direction, one may refine the description of the tripartite GME
region, where two tasks remain.  The first is a necessary and sufficient
condition on the record for compatibility with the mixed-state \(W\) class,
which would close the gap left by the sector bound.  The second concerns the
dependence of a state's record on the measurement planes.  The eight full
correlators are determined by the in-plane components of the three-body Pauli
correlation tensor, whose indices rotate as three-dimensional vectors under
local unitaries, so different planes read out different blocks of the same
tensor.  Which entanglement classes can be distinguished by choosing the
measurement planes remains open.

\begin{acknowledgments}
X. M. would like to thank Naomichi Hatano and the members of the
Hatano Group for their kind hospitality and support during his research
internship at the University of Tokyo. X. M. also thanks Ryuji Takagi
for valuable discussions and insightful comments on this work. This work
was supported by JSPS KAKENHI Grant Number JP22K13970 (J. L.).
\end{acknowledgments}

\section*{Data availability}
The data that support the findings of this article are openly
available~\cite{maTripartiteFixedMeasurementNumerics2026}.

\appendix

\section{Measurement-adapted coordinate transformation}
\label{app:coordinate-transform}

The measurement-adapted local Pauli basis and the Alice-first vector orderings
are defined in Eq.~\eqref{eq:adapted-local-frames} and
Eqs.~\eqref{eq:gamma-ordering} and~\eqref{eq:adapted-data-vector}, respectively,
while the coordinate maps \(\Lambda_{\boldsymbol\alpha}\) and
\(K_{\boldsymbol\alpha}\) are given in
Eqs.~\eqref{eq:coordinate-forward-map}--\eqref{eq:coordinate-inverse-map}.
For a nondegenerate measurement pair at Alice, the corresponding local
inverse operator relations are
\begin{equation}
  \tau_1^A=A_1,
  \qquad
  \tau_2^A=
  \frac{A_2-\cos\alpha_A\,A_1}{\sin\alpha_A},
  \label{app:eq:local-inverse-relations}
\end{equation}
with the analogous relations obtained by replacing
\((A,\alpha_A)\) by \((B,\alpha_B)\) or \((C,\alpha_C)\).
Taking tensor products of these three local relations and then taking
expectation values expresses every component of \(\boldsymbol w\) in terms
of the recorded components of \(\boldsymbol\gamma\).

Since \(\det L(\alpha_P)=\sin\alpha_P\), the determinant rule for
Kronecker products of three \(2\times2\) matrices gives
\begin{equation}
  \det\Lambda_{\boldsymbol\alpha}
  =
  \sin^4\alpha_A\,\sin^4\alpha_B\,\sin^4\alpha_C.
  \label{app:eq:lambda-determinant}
\end{equation}
Thus the inverse exists precisely when
\(\alpha_A,\alpha_B,\alpha_C\in(0,\pi)\).

Taking expectation values of the tensor products of the local inverse
relations gives the following formulas in the Alice-first order of
Eq.~\eqref{eq:adapted-data-vector}:
\begin{equation}
\begin{aligned}
  w_{111}&=\gamma_{111},\\
  w_{211}
  &=
  \frac{\gamma_{211}-\cos\alpha_A\,\gamma_{111}}{\sin\alpha_A},\\
  w_{121}
  &=
  \frac{\gamma_{121}-\cos\alpha_B\,\gamma_{111}}{\sin\alpha_B},\\
  w_{221}
  &=\frac{1}{\sin\alpha_A\sin\alpha_B}\Bigl[
  \gamma_{221}-\cos\alpha_A\,\gamma_{121}
  -\cos\alpha_B\,\gamma_{211}\\
  &\hspace{8em}
  +\cos\alpha_A\cos\alpha_B\,\gamma_{111}\Bigr].
\end{aligned}
\label{app:eq:inverse-first-charlie-slice}
\end{equation}
The remaining components in the same order are
\begin{equation}
\begin{aligned}
  w_{112}
  &=
  \frac{\gamma_{112}-\cos\alpha_C\,\gamma_{111}}{\sin\alpha_C},\\
  w_{212}
  &=\frac{1}{\sin\alpha_A\sin\alpha_C}\Bigl[
  \gamma_{212}-\cos\alpha_A\,\gamma_{112}
  -\cos\alpha_C\,\gamma_{211}\\
  &\hspace{8em}
  +\cos\alpha_A\cos\alpha_C\,\gamma_{111}\Bigr],\\
  w_{122}
  &=\frac{1}{\sin\alpha_B\sin\alpha_C}\Bigl[
  \gamma_{122}-\cos\alpha_B\,\gamma_{112}
  -\cos\alpha_C\,\gamma_{121}\\
  &\hspace{8em}
  +\cos\alpha_B\cos\alpha_C\,\gamma_{111}\Bigr].
\end{aligned}
\label{app:eq:inverse-second-charlie-slice}
\end{equation}
Finally,
\begin{equation}
\begin{aligned}
  w_{222}={}&\frac{1}{\prod_{P=A,B,C}\sin\alpha_P}\Bigl[
  \gamma_{222}-\cos\alpha_A\,\gamma_{122}\\
  &\quad-\cos\alpha_B\,\gamma_{212}
  -\cos\alpha_C\,\gamma_{221}\\
  &\quad+\cos\alpha_A\cos\alpha_B\,\gamma_{112}
  +\cos\alpha_A\cos\alpha_C\,\gamma_{121}\\
  &\quad+\cos\alpha_B\cos\alpha_C\,\gamma_{211}\\
  &\quad-\cos\alpha_A\cos\alpha_B\cos\alpha_C\,\gamma_{111}
  \Bigr].
\end{aligned}
\label{app:eq:inverse-w222}
\end{equation}
Together, these expressions give the full inverse transformation from the
recorded correlation vector \(\boldsymbol\gamma\) to the adapted correlation
vector \(\boldsymbol w\).  The formula for \(w_{222}\) is obtained by
substituting the inverse relation for the second adapted direction at Alice,
Bob, and Charlie.

\section{\texorpdfstring{$V_4$}{V4} symmetry and a symmetry-adapted realizing state}
\label{app:symmetry-reduction}

\subsection{Pauli expansion and the \texorpdfstring{$V_4$}{V4} twirl}

Let
\begin{equation}
  P_{\mu\nu\kappa}
  :=
  \tau_\mu^A\tp\tau_\nu^B\tp\tau_\kappa^C,
  \qquad
  \mu,\nu,\kappa\in\{0,1,2,3\},
  \label{app:eq:pauli-string-definition}
\end{equation}
where \(\tau_0^P=I_P\).  Every three-qubit density operator has the
Pauli expansion
\begin{equation}
 \rho=\frac18\sum_{\mu,\nu,\kappa=0}^{3}
 R_{\mu\nu\kappa}P_{\mu\nu\kappa},
 \qquad
 R_{\mu\nu\kappa}=\Tr(\rho P_{\mu\nu\kappa}).
 \label{app:eq:general-pauli-expansion}
\end{equation}
The \(V_4\) representation and group twirl are defined in
Eqs.~\eqref{eq:v4-unitaries} and \eqref{eq:v4-twirl-main}.  We use the
pair shorthand \(a\leftrightarrow BC\), \(b\leftrightarrow CA\), and
\(c\leftrightarrow AB\) below.

For any three-qubit state \(\rho\), the \(V_4\) twirl gives the uniform
mixture of the four symmetry-related states,
\begin{equation}
 \begin{aligned}
 \rho_G=\frac14\bigl(&\rho+U_a\rho U_a^\dagger\\
                     &+U_b\rho U_b^\dagger+U_c\rho U_c^\dagger\bigr).
 \end{aligned}
 \label{app:eq:v4-uniform-mixture}
\end{equation}
By cyclicity of the trace and the invariance of the transverse Pauli
strings in Eq.~\eqref{eq:v4-transverse-invariance},
\begin{equation}
 \begin{aligned}
 \Tr(\rho_G T_{ijk})
 &=\frac14\sum_{g\in V_4}\Tr(U_g\rho U_g^\dagger T_{ijk})\\
 &=\frac14\sum_{g\in V_4}\Tr(\rho U_g^\dagger T_{ijk}U_g)\\
 &=\Tr(\rho T_{ijk})=w_{ijk}.
 \end{aligned}
 \label{app:eq:v4-preserved-correlators}
\end{equation}
To determine which other Pauli coefficients survive the twirl, we define
\begin{equation}
  t(\mu)
  :=
  \begin{cases}
    1, & \mu\in\{1,2\},\\
    0, & \mu\in\{0,3\}.
  \end{cases}
  \label{app:eq:transverse-indicator}
\end{equation}
Conjugation by \(\tau_3\) changes the sign of a transverse factor and
fixes an identity or longitudinal factor.  Hence
\begin{equation}
\begin{aligned}
 U_aP_{\mu\nu\kappa}U_a^\dagger
 &=(-1)^{t(\nu)+t(\kappa)}P_{\mu\nu\kappa},\\
 U_bP_{\mu\nu\kappa}U_b^\dagger
 &=(-1)^{t(\kappa)+t(\mu)}P_{\mu\nu\kappa},\\
 U_cP_{\mu\nu\kappa}U_c^\dagger
 &=(-1)^{t(\mu)+t(\nu)}P_{\mu\nu\kappa}.
\end{aligned}
\label{app:eq:klein-pauli-action}
\end{equation}
The group twirl therefore acts diagonally on Pauli strings:
\begin{equation}
 \mathcal T_{V_4}(P_{\mu\nu\kappa})
 =m_{\mu\nu\kappa}^{(V_4)}P_{\mu\nu\kappa},
 \label{app:eq:twirl-on-pauli-string}
\end{equation}
where
\begin{equation}
\begin{aligned}
 m_{\mu\nu\kappa}^{(V_4)}
 =\frac14\Bigl[&1+(-1)^{t(\mu)+t(\nu)}
 +(-1)^{t(\mu)+t(\kappa)}\\
 &+(-1)^{t(\nu)+t(\kappa)}\Bigr].
\end{aligned}
\label{app:eq:twirl-selection-coefficient}
\end{equation}
For binary \(t(\mu),t(\nu),t(\kappa)\), this coefficient is one exactly
when all three values agree, and it is zero otherwise.  Thus
\begin{equation}
 m_{\mu\nu\kappa}^{(V_4)}=1
 \quad\Longleftrightarrow\quad
 t(\mu)=t(\nu)=t(\kappa).
 \label{app:eq:twirl-selection-rule}
\end{equation}
The twirl retains the all-transverse and all-\(\{0,3\}\) index classes and
removes every mixed class.  In particular, it leaves all eight prescribed
transverse three-body coefficients unchanged.  This selection rule gives the
Pauli-coefficient-space representation of
Proposition~\ref{prop:v4-data-preserving-twirl}.

\subsection{Constructive Pauli representation of \texorpdfstring{$\rho_{\mathrm{red}}$}{rho red}}

For constructive sufficiency, let \(q_{BC}\), \(q_{CA}\), and
\(q_{AB}\) denote the longitudinal pair correlations defined explicitly in
Eq.~\eqref{app:eq:sector-population-derivation}, with their constructive values
for \(\rho_{\mathrm{red}}\) specified in
Eq.~\eqref{app:eq:q-component-formulas}. It is convenient to choose the
symmetry-adapted state
\begin{equation}
 \begin{aligned}
 \rho_{\mathrm{red}}=\frac18\Bigl[&I^{\tp3}
 +q_{BC}\,I_A\tp\tau_3^B\tp\tau_3^C\\
 &+q_{CA}\,\tau_3^A\tp I_B\tp\tau_3^C
 +q_{AB}\,\tau_3^A\tp\tau_3^B\tp I_C\\
 &+\sum_{i,j,k=1}^{2}w_{ijk}\,
 \tau_i^A\tp\tau_j^B\tp\tau_k^C\Bigr].
 \end{aligned}
 \label{eq:rho_red}
\end{equation}
The transverse coefficients are fixed by the data.
Equation~\eqref{eq:rho_red} is the symmetry-adapted representative used in
the constructive sufficiency proof.

Pauli orthogonality gives \(\Tr\rho_{\mathrm{red}}=1\) and
\begin{equation}
 \Tr\!\left(\rho_{\mathrm{red}}T_{ijk}\right)=w_{ijk},
 \qquad i,j,k\in\{1,2\},
 \label{app:eq:rho-red-recovers-w}
\end{equation}
for every choice of the longitudinal coefficients.  Positivity is a separate
condition, established for the sufficiency construction by the sector
eigenvalues in Eq.~\eqref{eq:constructive-sector-eigenvalues-main}
(Appendix~\ref{app:quadratic-forms}).  Thus its
constructive role is algebraic: the chosen longitudinal coefficients set
the sector populations while leaving the prescribed transverse data fixed.

\subsection{Computational-basis matrix representation}

In the measurement-adapted computational basis of
Sec.~\ref{subsec:v4-sector-coherences}, use physical tensor order
\(A\tp B\tp C\) and the standard ordering
\[
 \begin{aligned}
 \mathcal B_{\mathrm{comp}}
 =\bigl(&\ket{000},\ket{001},\ket{010},\ket{011},\\
        &\ket{100},\ket{101},\ket{110},\ket{111}\bigr).
 \end{aligned}
\]
For the rescaled sector populations \(d_s\) and coherences \(\zeta_s\)
derived in Appendices~\ref{app:main-proof} and~\ref{app:quadratic-forms},
direct evaluation of Eq.~\eqref{eq:rho_red} gives
\begingroup
\small
\setlength{\arraycolsep}{1.5pt}
\renewcommand{\arraystretch}{0.92}
\begin{equation}
 \rho_{\mathrm{red}}
 =\frac18
 \begin{pmatrix}
 d_e &0&0&0&0&0&0&\zeta_e^*\\
 0&d_c&0&0&0&0&\zeta_c^*&0\\
 0&0&d_b&0&0&\zeta_b^*&0&0\\
 0&0&0&d_a&\zeta_a^*&0&0&0\\
 0&0&0&\zeta_a&d_a&0&0&0\\
 0&0&\zeta_b&0&0&d_b&0&0\\
 0&\zeta_c&0&0&0&0&d_c&0\\
 \zeta_e&0&0&0&0&0&0&d_e
 \end{pmatrix}.
 \label{eq:rho-red-full-matrix}
\end{equation}
\endgroup
The diagonal-sector order is
\((e,c,b,a,a,b,c,e)\).  Hermiticity fixes the upper antidiagonal entries
to \(\zeta_e^*,\zeta_c^*,\zeta_b^*,\zeta_a^*\), in that order.

Reordering this matrix by the ordered sector basis pairs in
Eq.~\eqref{eq:v4-sector-basis-pairs} produces, in the order \((e,a,b,c)\),
the four \(2\times2\) blocks of
Eq.~\eqref{eq:constructive-sector-blocks-main}.

\section{Character algebra, symmetry sectors, and sector coherences}
\label{app:main-proof}

\subsection{Computational-basis action and sign-pair shorthand}

Section~\ref{subsec:v4-twirling} defines the \(V_4\) representation, and
Sec.~\ref{subsec:v4-sector-coherences} fixes its sectors, characters, and
joint spectral projectors.  In the measurement-adapted computational basis,
\(Z\ket{x}=(-1)^x\ket{x}\), so the nonidentity unitaries act as
\begin{equation}
\begin{aligned}
 U_a\ket{xyz}&=(-1)^{y+z}\ket{xyz},\\
 U_b\ket{xyz}&=(-1)^{z+x}\ket{xyz},\\
 U_c\ket{xyz}&=(-1)^{x+y}\ket{xyz}.
\end{aligned}
\label{app:eq:three-qubit-parity-eigenvalues}
\end{equation}
For subsequent sign calculations, we use
\begin{equation}
\begin{aligned}
 e&\leftrightarrow(+,+),& a&\leftrightarrow(-,-),\\
 b&\leftrightarrow(-,+),& c&\leftrightarrow(+,-).
\end{aligned}
 \label{app:eq:sector-sign-pair-map}
\end{equation}
Here \(\epsilon\) and \(\eta\) are respectively the eigenvalues of
\(U_c=U_{AB}\) and \(U_b=U_{CA}\), so that the eigenvalue of
\(U_a=U_{BC}\) is \(\epsilon\eta\).  This shorthand maps directly to the
primary sector labels \((e,a,b,c)\).

\subsection{Longitudinal character transform}

For any density operator \(\rho\), define the rescaled sector populations
and longitudinal pair-parity expectations by
\begin{equation}
\begin{aligned}
 d_s&:=4\Tr(\Pi_s\rho),\\
 q_{BC}&:=\Tr(\rho U_a),\\
 q_{CA}&:=\Tr(\rho U_b),&
 q_{AB}&:=\Tr(\rho U_c).
\end{aligned}
 \label{app:eq:sector-population-derivation}
\end{equation}
Positivity gives \(d_s\ge0\), while the projector completeness established
in Sec.~\ref{subsec:v4-sector-coherences} gives \(\sum_s d_s=4\).
Fourier inversion of Eq.~\eqref{eq:v4-sector-projector-main} gives
\begin{equation}
 \begin{pmatrix}d_e\\d_a\\d_b\\d_c\end{pmatrix}
 =H_4
 \begin{pmatrix}1\\q_{BC}\\q_{CA}\\q_{AB}\end{pmatrix}
 \label{eq:H4-character-table}
\end{equation}
and, because \(H_4^2=4I_4\),
\begin{equation}
 \begin{pmatrix}1\\q_{BC}\\q_{CA}\\q_{AB}\end{pmatrix}
 =\frac14H_4
 \begin{pmatrix}d_e\\d_a\\d_b\\d_c\end{pmatrix}.
 \label{eq:hadamard-sector-inverse}
\end{equation}
These finite Fourier transforms connect the longitudinal parity expectations
and the rescaled sector populations.  The column order implements
\(a\leftrightarrow BC\), \(b\leftrightarrow CA\), and
\(c\leftrightarrow AB\).

\subsection{Party-covariant transverse orbits}

Use the transverse strings \(T_{ijk}\) and their \(V_4\)-invariance from
Eqs.~\eqref{eq:transverse-string-definition} and
\eqref{eq:v4-transverse-invariance}.

The two permutation-symmetric representatives \(T_{111}\) and \(T_{222}\)
generate the even- and odd-\(Y\) orbits.  Using
\(XZ=-iY\) in the physical tensor order \(A\tp B\tp C\), right
multiplication gives
\begin{equation}
\begin{aligned}
 T_{111}U_e&=T_{111},\\
 T_{111}U_a&=X\tp(XZ)\tp(XZ)=-T_{122},\\
 T_{111}U_b&=(XZ)\tp X\tp(XZ)=-T_{212},\\
 T_{111}U_c&=(XZ)\tp(XZ)\tp X=-T_{221}.
\end{aligned}
\label{app:eq:T111-even-orbit}
\end{equation}
Thus
\begin{equation}
 \mathcal O_{\mathrm{even}}
 =\{T_{111},-T_{122},-T_{212},-T_{221}\}.
 \label{app:eq:even-transverse-orbit}
\end{equation}
Similarly, \(YZ=iX\) gives
\begin{equation}
\begin{aligned}
 T_{222}U_e&=T_{222},\\
 T_{222}U_a&=Y\tp(YZ)\tp(YZ)=-T_{211},\\
 T_{222}U_b&=(YZ)\tp Y\tp(YZ)=-T_{121},\\
 T_{222}U_c&=(YZ)\tp(YZ)\tp Y=-T_{112},
\end{aligned}
\label{app:eq:T222-odd-orbit}
\end{equation}
so that
\begin{equation}
 \mathcal O_{\mathrm{odd}}
 =\{T_{222},-T_{211},-T_{121},-T_{112}\}.
 \label{app:eq:odd-transverse-orbit}
\end{equation}
No party is singled out in this organization; permutations of
\(A,B,C\) simply permute coordinates within each orbit.  For the sector
coherences, the ordered pairs of Eq.~\eqref{eq:v4-sector-basis-pairs} fix
Alice's bit of \(\ket{s,0}\).  Exchanging \(B\) and \(C\) therefore maps
\((\zeta_e,\zeta_a,\zeta_b,\zeta_c)\) to \((\zeta_e,\zeta_a,\zeta_c,\zeta_b)\),
whereas exchanging \(A\) and \(B\) gives
\((\zeta_e,\zeta_b^*,\zeta_a^*,\zeta_c)\) and exchanging \(A\) and \(C\)
gives \((\zeta_e,\zeta_c^*,\zeta_b,\zeta_a^*)\).  In every case the moduli
\(r_s\) are permuted.

Right-multiplying Eq.~\eqref{eq:v4-sector-projector-main} by these representatives
shows that the character row \(\chi_s\) supplies the signs within the
corresponding restricted orbit.  For the ordered basis pairs in
Eq.~\eqref{eq:v4-sector-basis-pairs}, direct one-qubit evaluation gives
\begin{equation}
\begin{aligned}
 \bra{s,1}T_{222}\ket{s,0}&=i\kappa_s,\\
 (\sigma_e,\sigma_a,\sigma_b,\sigma_c)&=(-1,-1,+1,+1).
\end{aligned}
 \label{app:eq:odd-orbit-sector-phases}
\end{equation}
The signs \(\kappa_s\) arise from the phases of the chosen ordered basis
pairs.  Rephasing either basis vector changes the phase of \(\zeta_s\), but
not its magnitude \(r_s=|\zeta_s|\).

\subsection{Hadamard reconstruction of the sector coherences}

Starting from the sector-coherence formula
Eq.~\eqref{eq:sector-coherence-from-w}, apply the character rows to
Eq.~\eqref{app:eq:T111-even-orbit} to obtain
\begin{equation}
 \begin{pmatrix}
 \operatorname{Re}\zeta_e\\\operatorname{Re}\zeta_a\\\operatorname{Re}\zeta_b\\\operatorname{Re}\zeta_c
 \end{pmatrix}
 =H_4
 \begin{pmatrix}
 w_{111}\\-w_{122}\\-w_{212}\\-w_{221}
 \end{pmatrix}.
 \label{app:eq:real-coherence-hadamard}
\end{equation}
Applying the same character rows to Eq.~\eqref{app:eq:T222-odd-orbit} and
then inserting the phases in Eq.~\eqref{app:eq:odd-orbit-sector-phases}
gives
\begin{equation}
 \begin{pmatrix}
 \operatorname{Im}\zeta_e\\\operatorname{Im}\zeta_a\\\operatorname{Im}\zeta_b\\\operatorname{Im}\zeta_c
 \end{pmatrix}
 =\operatorname{diag}(-1,-1,1,1)H_4
 \begin{pmatrix}
 w_{222}\\-w_{211}\\-w_{121}\\-w_{112}
 \end{pmatrix}.
 \label{app:eq:imag-coherence-hadamard}
\end{equation}
Thus, componentwise,
\begin{equation}
\begin{aligned}
 \zeta_e={}&w_{111}-w_{122}-w_{212}-w_{221}\\
 &+i(-w_{222}+w_{211}+w_{121}+w_{112}),\\
 \zeta_a={}&w_{111}-w_{122}+w_{212}+w_{221}\\
 &+i(-w_{222}+w_{211}-w_{121}-w_{112}),\\
 \zeta_b={}&w_{111}+w_{122}-w_{212}+w_{221}\\
 &+i( w_{222}+w_{211}-w_{121}+w_{112}),\\
 \zeta_c={}&w_{111}+w_{122}+w_{212}-w_{221}\\
 &+i( w_{222}+w_{211}+w_{121}-w_{112}).
\end{aligned}
\label{app:eq:zeta-sector-components}
\end{equation}
Under the local sign-pair encoding in
Eq.~\eqref{app:eq:sector-sign-pair-map}, these four equations are equivalently
\begin{equation}
\begin{aligned}
 \zeta_{\epsilon\eta}
 ={}&w_{111}-\epsilon w_{221}-\eta w_{212}
 -\epsilon\eta w_{122}\\
 &+i\bigl(w_{211}+\epsilon w_{121}+\eta w_{112}
 -\epsilon\eta w_{222}\bigr).
\end{aligned}
\label{eq:zeta-epsilon-eta}
\end{equation}
This compact form is retained for calculations that already use sign pairs;
the physical sector labels remain \(s\in\{e,a,b,c\}\).

\subsection{Real coefficient-space representation}

Only after the physical coherences are fixed do we introduce the real
computational vectors.  In the Alice-first ordering of
Eq.~\eqref{eq:adapted-data-vector}, they are
\begin{equation}
\begin{aligned}
\boldsymbol u_e^{\mathsf T}&=(1,0,0,-1,0,-1,-1,0),\\
\boldsymbol u_a^{\mathsf T}&=(1,0,0, 1,0, 1,-1,0),\\
\boldsymbol u_b^{\mathsf T}&=(1,0,0, 1,0,-1, 1,0),\\
\boldsymbol u_c^{\mathsf T}&=(1,0,0,-1,0, 1, 1,0).
\end{aligned}
\label{eq:sector-u-vector}
\end{equation}
\begin{equation}
\begin{aligned}
\boldsymbol v_e^{\mathsf T}&=(0,1, 1,0, 1,0,0,-1),\\
\boldsymbol v_a^{\mathsf T}&=(0,1,-1,0,-1,0,0,-1),\\
\boldsymbol v_b^{\mathsf T}&=(0,1,-1,0, 1,0,0, 1),\\
\boldsymbol v_c^{\mathsf T}&=(0,1, 1,0,-1,0,0, 1).
\end{aligned}
\label{eq:sector-v-vector}
\end{equation}
Equivalently, under Eq.~\eqref{app:eq:sector-sign-pair-map},
\begin{equation}
\begin{aligned}
 \boldsymbol u_{\epsilon\eta}
 &=\bigl(1,0,0,-\epsilon,0,-\eta,-\epsilon\eta,0\bigr)^{\mathsf T},\\
 \boldsymbol v_{\epsilon\eta}
 &=\bigl(0,1,\epsilon,0,\eta,0,0,-\epsilon\eta\bigr)^{\mathsf T}.
\end{aligned}
\label{app:eq:sign-pair-u-v}
\end{equation}
Equations~\eqref{app:eq:real-coherence-hadamard} and
\eqref{app:eq:imag-coherence-hadamard} then read
\begin{equation}
 \operatorname{Re}\zeta_s=\boldsymbol u_s^{\mathsf T}\boldsymbol w,
 \qquad
 \operatorname{Im}\zeta_s=\boldsymbol v_s^{\mathsf T}\boldsymbol w.
 \label{app:eq:zeta-coefficient-vectors}
\end{equation}
Define
\begin{equation}
 Q_s:=\boldsymbol u_s\boldsymbol u_s^{\mathsf T}
 +\boldsymbol v_s\boldsymbol v_s^{\mathsf T}.
 \label{eq:sector-quadratic-form}
\end{equation}
The vectors obey
\begin{align}
 \boldsymbol u_s^{\mathsf T}\boldsymbol v_t&=0,
 \label{app:eq:u-v-orthogonal}\\
 \boldsymbol u_s^{\mathsf T}\boldsymbol u_t
 &=\boldsymbol v_s^{\mathsf T}\boldsymbol v_t=4\delta_{st}.
 \label{app:eq:u-v-sector-orthogonal}
\end{align}
Consequently, \(Q_s/4\) is a rank-two orthogonal projector in the
eight-dimensional coefficient space, with
\begin{equation}
 Q_sQ_t=4\delta_{st}Q_s,
 \label{app:eq:Q-projector-relation}
\end{equation}
and
\begin{equation}
 \sum_{s\in\{e,a,b,c\}}Q_s=4I_8.
 \label{app:eq:Q-completeness}
\end{equation}
The Hilbert-space projector \(\Pi_s\) and coefficient-space projector
\(Q_s/4\) are distinct objects.  Finally,
\begin{equation}
 r_s^2=|\zeta_s|^2
 =\boldsymbol w^{\mathsf T}Q_s\boldsymbol w.
 \label{app:eq:sector-magnitude-adapted}
\end{equation}
The resulting coherence magnitude enters the sector positivity condition
used in Appendix~\ref{app:quadratic-forms}.
Summing over sectors and using Eq.~\eqref{app:eq:Q-completeness} gives the
direct Parseval identity
\begin{equation}
 \sum_{s\in\{e,a,b,c\}}|\zeta_s|^2
 =4\boldsymbol w^{\mathsf T}\boldsymbol w.
 \label{app:eq:parseval}
\end{equation}

\section{Longitudinal inversion and constructive data recovery}
\label{app:quadratic-forms}

\subsection{Constructive longitudinal inversion}

Assume the realizability condition of
Theorem~\ref{thm:fixed-measurement-realizability} and use the constructive
sector populations in Eq.~\eqref{eq:constructive-sector-populations-main}.
Applying the inverse character transform
Eq.~\eqref{eq:hadamard-sector-inverse} in the sector order \((e,a,b,c)\)
gives
\begin{equation}
\begin{aligned}
 q_{BC}&=\frac14(d_e+d_a-d_b-d_c),\\
 q_{CA}&=\frac14(d_e-d_a+d_b-d_c),\\
 q_{AB}&=\frac14(d_e-d_a-d_b+d_c).
\end{aligned}
\label{app:eq:q-component-formulas}
\end{equation}
The first component of the transform is one because \(\sum_s d_s=4\).
Moreover, \(d_s/4\) is a probability distribution, so each nontrivial
character expectation satisfies
\(|q_{BC}|,|q_{CA}|,|q_{AB}|\le1\).

\subsection{Full-data recovery}

Insert Eq.~\eqref{app:eq:q-component-formulas} into the Pauli representation
Eq.~\eqref{eq:rho_red}.  The sector blocks and eigenvalues in
Eqs.~\eqref{eq:constructive-sector-blocks-main} and
\eqref{eq:constructive-sector-eigenvalues-main} establish positivity and unit
trace for this realizing state.

It remains to verify recovery of the complete measured vector.  The
orthogonality relations in Eq.~\eqref{app:eq:u-v-sector-orthogonal} give the
inverse sector transform
\begin{equation}
 \boldsymbol w
 =\frac14\sum_{s\in\{e,a,b,c\}}
 \left[
 \operatorname{Re}\zeta_s\,\boldsymbol u_s
 +\operatorname{Im}\zeta_s\,\boldsymbol v_s
 \right].
 \label{app:eq:w-from-zeta}
\end{equation}
The factor \(1/4\) follows from
\(\boldsymbol u_s^{\mathsf T}\boldsymbol u_t
=\boldsymbol v_s^{\mathsf T}\boldsymbol v_t=4\delta_{st}\).
Equation~\eqref{app:eq:w-from-zeta} recovers all eight \(w_{ijk}\), in
agreement with the Pauli-orthogonality check
Eq.~\eqref{app:eq:rho-red-recovers-w}.  Finally,
\begin{equation}
 \boldsymbol\gamma
 =\Lambda_{\boldsymbol\alpha}\boldsymbol w
 \label{app:eq:gamma-from-constructive-state}
\end{equation}
recovers the prescribed experimental full-correlation vector.

\section{Separable-sector bounds and the exact biseparable correlation body}
\label{app:entanglement-proofs}

This appendix uses the local sign-pair shorthand of
Eq.~\eqref{app:eq:sector-sign-pair-map} for the primary sector order
\((e,a,b,c)\).  For the signs \(\epsilon,\eta\) write
\(\bar\epsilon:=(1-\epsilon)/2\) and \(\bar\eta:=(1-\eta)/2\) for the
corresponding bits.  The ordered basis pair of the sector
\(s\leftrightarrow(\epsilon,\eta)\) used in
Sec.~\ref{sec:fixed-measurement-quantum} is then
\(\ket{s,0}=\ket{0,\bar\epsilon,\bar\eta}\) and
\(\ket{s,1}=\ket{1,1-\bar\epsilon,1-\bar\eta}\).

\subsection{Fully separable pure states and convex extension}
\label{appsubsec:fsp-proof}

For the normalized product state
\begin{equation}
 \ket\psi=(\lambda_0\ket0+\lambda_1\ket1)\tp
 (\mu_0\ket0+\mu_1\ket1)\tp(\nu_0\ket0+\nu_1\ket1),
 \label{app:eq:general-product-state}
\end{equation}
the sector matrix element gives
\begin{equation}
 r_{\epsilon\eta}
 =8|\lambda_0\lambda_1|\,|\mu_0\mu_1|\,
 |\nu_0\nu_1|.
 \label{eq:app-fsp-factorization}
\end{equation}
For each normalized local pair \((x_0,x_1)\),
\(2|x_0x_1|\le|x_0|^2+|x_1|^2=1\), with equality if and only if
\(|x_0|=|x_1|=1/\sqrt2\).  Thus
\(r_{\epsilon\eta}\le1\), with equality if and only if
\begin{equation}
 |\lambda_0|=|\lambda_1|=|\mu_0|=|\mu_1|
 =|\nu_0|=|\nu_1|=\frac1{\sqrt2}.
 \label{eq:app-fsp-equality-condition}
\end{equation}
The pure equality profile is therefore \((1,1,1,1)\) in the fixed
\((e,a,b,c)\) order.

Write a general fully separable state as
\begin{equation}
 \rho_{\FSP}=\sum_kp_k\ket{\psi_k^{\rm prod}}
 \bra{\psi_k^{\rm prod}}.
 \label{app:eq:fsp-decomposition}
\end{equation}
Linearity and the triangle inequality then yield
\begin{equation}
\begin{aligned}
 \zeta_{\epsilon\eta}(\rho_{\FSP})
 &=\sum_kp_k\zeta_{\epsilon\eta}(\psi_k^{\rm prod}),\\
 r_{\epsilon\eta}(\rho_{\FSP})
 &\le\sum_kp_k|\zeta_{\epsilon\eta}(\psi_k^{\rm prod})|
 \le\sum_kp_k=1.
\end{aligned}
\label{eq:app-fsp-convex-bound}
\end{equation}
Phase differences mean that a mixed \(\FSP\) state need not retain a uniform
four-sector modulus profile.

\subsection{Failure of the FSP single-sector converse}
\label{appsubsec:fsp-counterexample}

For \(\boldsymbol\zeta^\star\) in Eq.~\eqref{eq:fsp-counterexample},
all four sector moduli are equal to one.  We first recall that every
pure product state satisfies
\begin{equation}
 \zeta_e\zeta_a=\zeta_b\zeta_c.
 \label{eq:app-product-phase-relation}
\end{equation}
Indeed, this follows directly by multiplying the four intrasector matrix
elements in the product-state expression.  In contrast,
\begin{equation}
 \zeta_e^{\star}\zeta_a^{\star}=-1,
 \qquad
 \zeta_b^{\star}\zeta_c^{\star}=1.
 \label{eq:app-counterexample-phase-violation}
\end{equation}

Suppose, for contradiction, that
\(\zeta^\star=\sum_kp_k\zeta^{(k)}\) arose from an FSP decomposition.  For
every sector coordinate \(i\), the two inequalities
\begin{equation}
 1=\left|\sum_kp_k\zeta_i^{(k)}\right|
 \le\sum_kp_k|\zeta_i^{(k)}|\le\sum_kp_k=1
 \label{app:eq:fsp-extreme-phase-chain}
\end{equation}
are equalities.  Thus every component of nonzero weight has unit modulus in
every coordinate, and equality in the complex triangle inequality forces
its phase in every coordinate to agree with that of \(\zeta^\star_i\).
Consequently every such pure product component would have sector vector
\(\zeta^\star\), in contradiction with
Eq.~\eqref{eq:app-product-phase-relation}.  Hence \(\zeta^\star\) has no
FSP realization.

For this record, Eq.~\eqref{eq:constructive-sector-populations-main}
gives \(d_s=1\) for all four sectors.  Thus \(8\rho_{\mathrm{red}}\)
in Eq.~\eqref{eq:rho-red-full-matrix} is the matrix in Example~2 of
Han and Kye~\cite{hanRolePhasesDetecting2017} for \(p=q=1\).

\subsection{Fixed-bipartition phase constructions}
\label{appsubsec:fixed-bipartition-constructions}

For completeness, the generic fixed-bipartition amplitude formulas are
\begin{align}
 r_{\epsilon\eta}^{AB|C}
 &=8|\phi_{0\bar\epsilon}^{AB}\phi_{1,1-\bar\epsilon}^{AB}|
 |\nu_{\bar\eta}\nu_{1-\bar\eta}|\le2,
 \label{eq:app-ab-c-bound}\\
 r_{\epsilon\eta}^{AC|B}
 &=8|\phi_{0\bar\eta}^{AC}\phi_{1,1-\bar\eta}^{AC}|
 |\mu_{\bar\epsilon}\mu_{1-\bar\epsilon}|\le2,
 \label{eq:app-ac-b-bound}\\
 r_{\epsilon\eta}^{A|BC}
 &=8|\lambda_0\lambda_1|
 |\xi_{\bar\epsilon \bar\eta}^{BC}
 \xi_{1-\bar\epsilon,1-\bar\eta}^{BC}|\le2.
 \label{eq:app-a-bc-bound}
\end{align}
Here \(\phi^{AB}_{ij}\), \(\phi^{AC}_{ik}\), and \(\xi^{BC}_{jk}\) are
normalized two-qubit amplitudes, while
\(\lambda_i,\mu_i,\nu_i\) are normalized one-qubit amplitudes.  Each
displayed upper bound follows by applying \(2|xy|\le |x|^2+|y|^2\) to the
two indicated complementary coefficients.

We now construct independently phased saturation on an arbitrary pair.  For
\(AB|C\), fix \(\epsilon\) and set
\begin{equation}
\begin{aligned}
 \ket{\Phi_\epsilon(\theta)}_{AB}
 &=\frac1{\sqrt2}\left(
 \ket{0,\bar\epsilon}+e^{i\theta}\ket{1,1-\bar\epsilon}\right),\\
 \ket{\psi_C(\varphi)}
 &=\frac1{\sqrt2}\left(\ket0+e^{i\varphi}\ket1\right).
\end{aligned}
\label{eq:app-ab-c-phase-construction}
\end{equation}
Directly from the ordered sector basis,
\begin{equation}
\begin{aligned}
 \zeta_{\epsilon,+}&=2e^{i(\theta+\varphi)},&
 \zeta_{\epsilon,-}&=2e^{i(\theta-\varphi)},\\
 \zeta_{-\epsilon,+}&=0,&
 \zeta_{-\epsilon,-}&=0.
\end{aligned}
\label{eq:app-ab-c-phased-pair}
\end{equation}
As \(\theta\) and \(\varphi\) vary, the two phase combinations
\(\theta+\varphi\) and \(\theta-\varphi\) cover arbitrary phase pairs modulo
\(2\pi\).  Hence Eq.~\eqref{eq:app-ab-c-phased-pair} realizes independent
phases on the two populated sectors.
Permuting the parties gives the corresponding constructions for \(AC|B\)
and \(A|BC\).  Arrange the sectors in a \(2\times2\) array with first row
\((e,a)\) and second row \((b,c)\).  The \(AB|C\), \(AC|B\), and
\(A|BC\) pairings are then respectively the two diagonals, the two columns,
and the two rows.  Together, these are exactly the six unordered pairs of the
four sectors.

\subsection{Pair bidiscs and global convex decomposition}
\label{appsubsec:pair-bidiscs}

Index the four sectors by \(i\in\{1,2,3,4\}\) in the fixed order
\((e,a,b,c)\), and define the pair bidisc
\begin{equation}
 \Delta_{ij}:=
 \{\zeta\in\mathbb C^4:\zeta_k=0\ (k\notin\{i,j\}),\
 |\zeta_i|\le2,\ |\zeta_j|\le2\}.
 \label{eq:app-pair-bidisc}
\end{equation}
Let \(\mathbb T:=\{z\in\mathbb C:|z|=1\}\) be the unit circle and
\(\overline{\mathbb D}:=\{z\in\mathbb C:|z|\le1\}\) the closed unit disc.
The phase constructions above realize the torus
\(2\mathbb T\times2\mathbb T\) on the distinguished pair.  Since
\(\operatorname{conv}(\mathbb T)=\overline{\mathbb D}\), independent convex
mixing of the two phase variables gives
\begin{equation}
 \operatorname{conv}(2\mathbb T\times2\mathbb T)
 =2\overline{\mathbb D}\times2\overline{\mathbb D}.
 \label{eq:app-bidisc-convex-hull}
\end{equation}
Consequently \(\Delta_{ij}\subseteq\mathcal Z_{\BSP}\) for every one of
the six unordered pairs \(i,j\).

For arbitrary \(\zeta\) satisfying the right-hand side of
Eq.~\eqref{eq:bsp-sector-body}, set
\begin{equation}
 x_i:=\frac{|\zeta_i|}{2},
 \qquad
 P:=\{x\in[0,1]^4:\sum_i x_i\le2\}.
 \label{eq:app-normalized-modulus-polytope}
\end{equation}
The vertices of \(P\) are precisely
\begin{equation}
 \operatorname{vert}(P)=\{0\}\cup\{\mathbf e_i\}_{i=1}^{4}
 \cup\{\mathbf e_i+\mathbf e_j\}_{1\le i<j\le4}.
 \label{eq:app-modulus-polytope-vertices}
\end{equation}
To see this, a vertex with inactive sum inequality has every coordinate at a
box endpoint.  If the sum inequality is active, all but at most one
coordinate are at box endpoints; the remaining coordinate is then
\(2\) minus an integer and is also an endpoint.  Thus every vertex is a
\(0\)-\(1\) vector with at most two nonzero entries, and every listed vector
is plainly a vertex.

Write \(x=\sum_\ell p_\ell y^{(\ell)}\) as a convex combination of these
vertices.  Define a phase
\begin{equation}
 \omega_i=
 \begin{cases}
 \zeta_i/|\zeta_i|,&\zeta_i\ne0,\\
 1,&\zeta_i=0,
 \end{cases}
 \qquad
 \zeta_i^{(\ell)}:=2\omega_i y_i^{(\ell)}.
 \label{eq:app-complex-vertex-lift}
\end{equation}
Each nonzero \(\zeta^{(\ell)}\) belongs to a pair bidisc, while the zero
vector is realized by a fully mixed state.  Hence every
\(\zeta^{(\ell)}\) has a BSP realization, and
\begin{equation}
 \sum_\ell p_\ell\zeta_i^{(\ell)}
 =2\omega_i\sum_\ell p_\ell y_i^{(\ell)}
 =2\omega_i x_i=\zeta_i
 \label{eq:app-global-complex-decomposition}
\end{equation}
for each \(i\).  Convexly mixing the associated states proves the
sufficiency direction of Theorem~\ref{thm:exact-bsp-sector-body}.

Because the construction matches the complex sector amplitudes, the inverse
sector transform in Eq.~\eqref{app:eq:w-from-zeta} and the experimental
coordinate transform in Eq.~\eqref{eq:coordinate-bijection} recover the
complete eight-dimensional full-correlation vector.

% Change of adapted basis and the W-class bound (added 2026-12-04; Sec. III F).
\section{Change of adapted basis and the \texorpdfstring{\(W\)}{W}-class bound}
\label{app:basis-covariance}

This appendix proves Lemma~\ref{lem:basis-covariance} and
Proposition~\ref{prop:w-sector-bound}, derives the records quoted in
Sec.~\ref{subsec:measurement-planes}, and shows that the \(W\)-class bound is
not sufficient.

\subsection{Proof of Lemma~\ref{lem:basis-covariance}}
\label{appsubsec:basis-covariance-proof}

Let \(V=V_A\tp V_B\tp V_C\) with \(\tau_k'^{P}=V_P\tau_k^PV_P^\dagger\).
Then \(U_g'=VU_gV^\dagger\) for every \(g\in V_4\) in
Eq.~\eqref{eq:v4-unitaries}, and \(T_{ijk}'=VT_{ijk}V^\dagger\).  Inserting
the first relation into Eq.~\eqref{eq:v4-twirl-main} gives
\begin{equation}
 \mathcal T_{V_4}'(\rho)
 =\frac14\sum_{g\in V_4}VU_gV^\dagger\rho\,VU_g^\dagger V^\dagger
 =V\,\mathcal T_{V_4}\bigl(V^\dagger\rho V\bigr)V^\dagger.
 \label{eq:app-fc-twirl}
\end{equation}
The vectors \(V\ket x\) are eigenvectors of \(\tau_3'\), and
\(\bra xV^\dagger\tau_k'V\ket y=\bra x\tau_k\ket y\), so \(\tau_1'=X\) and
\(\tau_2'=Y\) in this basis.  The phase convention below
Eq.~\eqref{eq:adapted-local-frames} fixes each local basis only up to a
common phase \(e^{i\vartheta_P}\).  The two vectors \(\ket{s,0}'\) and
\(\ket{s,1}'\) then acquire the same factor
\(e^{i(\vartheta_A+\vartheta_B+\vartheta_C)}\), which cancels in the
off-diagonal element.  With \(\ket{s,x}'=V\ket{s,x}\),
Eq.~\eqref{eq:sector-coherence-definition-main} gives
\begin{equation}
 \begin{aligned}
 \zeta_s'(\rho)
 &=8\bra{s,1}V^\dagger\mathcal T_{V_4}'(\rho)V\ket{s,0}\\
 &=8\bra{s,1}\mathcal T_{V_4}\bigl(V^\dagger\rho V\bigr)\ket{s,0}
 =\zeta_s\bigl(V^\dagger\rho V\bigr).
 \end{aligned}
 \label{eq:app-fc-zeta}
\end{equation}

\subsection{Phases and sector relabelings}
\label{appsubsec:basis-relabelings}

Let \(\ket{s,0}=\ket{x_Ax_Bx_C}\).  A rotation about \(\tau_3^P\),
\(V_P=e^{-i\theta_P\tau_3^P/2}\), is diagonal in the adapted basis, and
Eq.~\eqref{eq:app-fc-zeta} gives
\begin{equation}
 \zeta_s'=\exp\Bigl[-i\sum_P(-1)^{x_P}\theta_P\Bigr]\zeta_s,
 \qquad r_s'=r_s.
 \label{eq:app-fc-inplane}
\end{equation}
Reversing \(\tau_3^A\) with \(V_A=\tau_1^A\) maps
\((\tau_1^A,\tau_2^A,\tau_3^A)\) to \((\tau_1^A,-\tau_2^A,-\tau_3^A)\) and
flips Alice's bit in every basis vector.  It sends
\((\ket{e,0},\ket{e,1})\) to \((\ket{a,1},\ket{a,0})\) and
\((\ket{b,0},\ket{b,1})\) to \((\ket{c,1},\ket{c,0})\), so
\begin{equation}
 (\zeta_e',\zeta_a',\zeta_b',\zeta_c')
 =(\zeta_a^*,\zeta_e^*,\zeta_c^*,\zeta_b^*).
 \label{eq:app-fc-reversal}
\end{equation}
Reversal at Bob gives
\((\zeta_e',\zeta_a',\zeta_b',\zeta_c')=(\zeta_b,\zeta_c,\zeta_e,\zeta_a)\),
and reversal at Charlie gives
\((\zeta_c,\zeta_b,\zeta_a,\zeta_e)\); no complex conjugation occurs because
the ordered pairs of Eq.~\eqref{eq:v4-sector-basis-pairs} fix Alice's bit
of \(\ket{s,0}\).  Exchanging the labels of the two settings at one
party is such a reversal followed by a rotation about \(\tau_3^P\).

\subsection{Records in common and per-site planes}
\label{appsubsec:plane-records}

For a basis vector labeled by \(x\in\{0,1\}^3\) write
\(\sigma_P=(-1)^{x_P}\).  Since complementation reverses every sign,
\(r_s=8|\langle x|\psi\rangle|\,|\langle\bar x|\psi\rangle|\) for a pure
state \(\psi\), where \(\ket{s,0}=\ket x\).  Phases of the basis vectors do
not affect these moduli.

In the \(YZ\) plane, \(\tau_3=X\), and the adapted basis is
\(\ket\pm\) up to phases, with \(|\langle\pm|0\rangle|=1/\sqrt2\) and
\(\langle\pm|1\rangle=\pm\langle\pm|0\rangle\).  Up to phases,
\begin{equation}
 \begin{gathered}
 \langle x|W\rangle=\frac{\sigma_A+\sigma_B+\sigma_C}{2\sqrt6},
 \qquad
 \langle x|\mathrm{GHZ}^+\rangle=\frac{1+\sigma_A\sigma_B\sigma_C}{4},\\
 |\langle x|000\rangle|=\frac1{2\sqrt2}.
 \end{gathered}
 \label{eq:app-fc-yz-amplitudes}
\end{equation}
Hence \(r_s=(\sigma_A+\sigma_B+\sigma_C)^2/3\) for \(\ket W\), \(r_s=0\)
for \(\ket{\mathrm{GHZ}^+}\) because one of the two amplitudes vanishes, and
\(r_s=1\) for \(\ket{000}\).  In the \(ZX\) plane, \(\tau_3=Y\), and the
adapted basis is \((\ket0\pm i\ket1)/\sqrt2\) up to phases.  The factor
\(\langle x_P|1\rangle\) acquires \(-i\sigma_P\) in place of \(\sigma_P\).
The \(W\) amplitudes change only by a global phase,
\(\langle x|\mathrm{GHZ}^+\rangle=(1+i\sigma_A\sigma_B\sigma_C)/4\) has
modulus \(1/(2\sqrt2)\) for every \(x\), and the records in
Table~\ref{tab:plane-examples} follow.

If every plane contains \(Z\) and the normal at party \(P\) has azimuth
\(\phi_P\), the adapted basis is
\((\ket0\pm e^{i\phi_P}\ket1)/\sqrt2\) up to phases, and
\begin{equation}
 r_s=\frac13\Bigl|\sum_P\sigma_Pe^{i\phi_P}\Bigr|^2,
 \qquad
 \sum_sr_s=4.
 \label{eq:app-fc-per-site}
\end{equation}
The sum follows because the sign vectors \((\sigma_A,\sigma_B,\sigma_C)\)
of \(\ket{e,0},\ldots,\ket{c,0}\) form a \(4\times3\) matrix \(S\) with
\(S^{\mathsf T}S=4I_3\): its columns are three columns of a \(4\times4\)
Hadamard matrix.  The moduli of every
such record therefore lie on the face \(\sum_sr_s=4\) shown in
Fig.~\ref{fig:realizability-geometry}(a).
Equal azimuths give \((3,\tfrac13,\tfrac13,\tfrac13)\), whereas azimuths
\(0\), \(2\pi/3\), and \(4\pi/3\) give \((0,\tfrac43,\tfrac43,\tfrac43)\),
a BSP-compatible record.

\(\ket W\) is invariant, up to a global phase, under a common rotation about
\(Z\), so in a common plane only the angle \(\theta\) between its normal and
\(Z\) matters.  With the adapted basis
\(\cos\frac\theta2\ket0+\sin\frac\theta2\ket1\) and
\(-\sin\frac\theta2\ket0+\cos\frac\theta2\ket1\), and in a suitable
orientation of the adapted bases,
\begin{equation}
 r_e=3|\sin\theta|^3,
 \qquad
 r_a=r_b=r_c=\tfrac13|\sin\theta|\,\bigl|9\sin^2\theta-8\bigr|.
 \label{eq:app-fc-tilted}
\end{equation}
The second expression never exceeds \(1\), so the record certifies GME if
and only if \(|\sin\theta|>(2/3)^{1/3}\), that is,
\(60.9^\circ<\theta<119.1^\circ\).

\subsection{GHZ-fidelity bound}
\label{appsubsec:ghz-fidelity}

For a sector \(s\) and a phase \(\phi\), let
\(\ket{g_{s,\phi}}=(\ket{s,0}+e^{i\phi}\ket{s,1})/\sqrt2\).  Bit flips at the
parties with \(x_P=1\), followed by a local phase rotation, map
\(\ket{g_{s,\phi}}\) to \(\ket{\mathrm{GHZ}^+}\).  Write
\(p_x=\bra{s,x}\rho\ket{s,x}\) and \(c_s=\bra{s,1}\rho\ket{s,0}\); the
projector \(\Pi_s\) leaves both vectors invariant, so \(\zeta_s=8c_s\).  For
\(\phi=\arg c_s\), with \(\phi\) arbitrary if \(c_s=0\),
\begin{equation}
 \bra{g_{s,\phi}}\rho\ket{g_{s,\phi}}
 =\tfrac12(p_0+p_1)+|c_s|
 \ge2|c_s|
 =\tfrac14r_s,
 \label{eq:app-fc-fidelity}
\end{equation}
because positivity gives \(|c_s|\le\sqrt{p_0p_1}\le\frac12(p_0+p_1)\).
Let \(F_{\mathrm{GHZ}}(\rho)\) be the largest fidelity
\(\bra\psi\rho\ket\psi\) of \(\rho\) with a state \(\ket\psi\) locally
unitarily equivalent to \(\ket{\mathrm{GHZ}^+}\).  Then
\(r_s\le4F_{\mathrm{GHZ}}(\rho)\) in every nondegenerate configuration.  Every \(W\)-class state
obeys \(F_{\mathrm{GHZ}}\le3/4\)
\cite{acinClassificationMixedThreequbit2001b}, which proves
Proposition~\ref{prop:w-sector-bound}; the \(YZ\) record of \(\ket W\) shows
that the bound is attained.  Every biseparable state obeys
\(F_{\mathrm{GHZ}}\le1/2\)
\cite{seevinckSufficientConditionsThreeparticle2002,guhneTothEntanglementDetection2009},
which gives Proposition~\ref{prop:bsp-sector-bound} again.

\subsection{The bound is not sufficient}
\label{appsubsec:w-gap}

Suppose that \(\sum_sr_s=4\).  Then
\begin{equation}
 4=8\sum_s|c_s|
 \le8\sum_s\sqrt{p_{s,0}p_{s,1}}
 \le4\sum_s(p_{s,0}+p_{s,1})
 =4,
 \label{eq:app-fc-face}
\end{equation}
so every inequality is an equality.  Hence
\(p_{s,0}=p_{s,1}=|c_s|=r_s/8\), and
\(\Pi_s\rho\Pi_s=\frac{r_s}{4}\ket{g_s}\bra{g_s}\) with
\(\ket{g_s}=\ket{g_{s,\arg c_s}}\).  If \(\ket v\in\mathcal H_s\) is
orthogonal to \(\ket{g_s}\), then \(\bra v\rho\ket v=0\), and positivity
gives \(\rho\ket v=0\).  Every realization is therefore supported on
\(\operatorname{span}\{\ket{g_s}:r_s>0\}\) and satisfies
\(\bra{g_s}\rho\ket{g_s}=r_s/4\).

For the record \((t,4-t,0,0)\) with \(0<t<4\), the support is contained in
\(\operatorname{span}\{\ket{g_e},\ket{g_a}\}\).  Write
\(\ket{g_e}=(\ket{000}+e^{i\phi_e}\ket{111})/\sqrt2\) and
\(\ket{g_a}=(\ket{011}+e^{i\phi_a}\ket{100})/\sqrt2\).  For
\(\ket\psi=\cos\vartheta\ket{g_e}+e^{i\omega}\sin\vartheta\ket{g_a}\), the
three-tangle of Ref.~\cite{coffmanDistributedEntanglement2000} is
\begin{equation}
 \tau_{ABC}(\psi)
 =\bigl|\cos^2\vartheta\,e^{i\phi_e}
 -e^{2i\omega}\sin^2\vartheta\,e^{i\phi_a}\bigr|^2,
 \label{eq:app-fc-tangle}
\end{equation}
which vanishes only if \(\cos^2\vartheta=\sin^2\vartheta=\frac12\).  A
\(W\)-class realization is a mixture of pure states with
\(\tau_{ABC}=0\), each in the support of \(\rho\), so it has
\(\bra{g_e}\rho\ket{g_e}=\frac12\), that is, \(t=2\).  Hence
\((t,4-t,0,0)\) has no \(W\)-class realization for \(t\ne2\), although
\(r_{\max}=t\le3\) for \(2<t\le3\).

Conversely, \(D^{\dagger\tp3}\ket W\) is locally unitarily equivalent to
\(\ket W\), and, by Lemma~\ref{lem:basis-covariance}, its record in the
\(XY\) plane is \((3,\tfrac13,\tfrac13,\tfrac13)\).  For \(2/3<p\le1\), the
\(W\)-class state
\(pD^{\dagger\tp3}\ket W\bra WD^{\tp3}+(1-p)I_8/8\) has the record
\(p(3,\tfrac13,\tfrac13,\tfrac13)\) with \(r_{\max}=3p\in(2,3]\).  For
\(2<r_{\max}\le3\), the value of \(r_{\max}\) alone therefore does not decide
\(W\)-class compatibility, as stated in
Table~\ref{tab:rmax-entanglement-conclusions}.

% Appendix G.  Third discussion draft for Section IV, 28 December 2026.
\section{Proofs for full-correlation reductions and singular geometries}
\label{app:degenerate-limits}

\subsection{Normalized factorization of the experimental slices}
\label{appsubsec:raw-factorization}

We first give the normalized factorization in
Eq.~\eqref{eq:raw-slice-factorization} without choosing one of the two
slices as a reference.  Assume that all three local measurement pairs
are nondegenerate and that
\(\boldsymbol\gamma\in\mathcal K_C^{(1)}\).
For \(G_C\ne0\), let \(v^{\mathsf T}\) be any nonzero row of \(G_C\).
Since every row is proportional to \(v^{\mathsf T}\), we have
\(R_z=v_z V\) for some real \(2\times2\) matrix \(V\).  Put
\begin{equation}
 \begin{aligned}
 b&=(v^{\mathsf T}H_C^{-1}v)^{1/2},&
 q&=v/b,\\
 h&=H_C^{-1}q,&
 T&=\sum_{z=1}^2 h_zR_z .
 \end{aligned}
 \label{app:eq:normalized-raw-factorization}
\end{equation}
Then \(q^{\mathsf T}h=1\), \(T=bV\), and \(R_z=q_zT\).
Replacing \(v\) by any nonzero multiple of \(v\) changes at most
the common sign of \(q\) and \(T\).

If \(R_1\ne0\), write \(R_2=\lambda R_1\) and take the direction
\(v=(1,\lambda)^{\mathsf T}\).  Substitution in
Eq.~\eqref{eq:charlie-expectation-ellipse} gives
\begin{equation}
 \begin{aligned}
 \kappa(\lambda)&:=\sqrt{1+
 \frac{(\lambda-\cos\alpha_C)^2}{\sin^2\alpha_C}},\\
 q&=(1,\lambda)^{\mathsf T}/\kappa(\lambda),\qquad
 T=\kappa(\lambda)R_1 .
 \end{aligned}
 \label{eq:raw-slice-scale}
\end{equation}
Thus the first slice retains its original scale precisely when
\(\lambda=\cos\alpha_C\), as in
Corollary~\ref{cor:canonical-bipartite-reduction}.
If \(R_1=0\) and \(R_2\ne0\), take \(v=(0,1)^{\mathsf T}\).
Then \(q=(0,\sin\alpha_C)^{\mathsf T}\) and \(T=R_2/\sin\alpha_C\).

To see why the boundary normalization suffices, suppose that a
nonzero record admits a product realization with two-qubit state
\(\sigma'_{AB}\), table \(T'\), and Charlie's expectations \(q'\).
Let \(a=[(q')^{\mathsf T}H_C^{-1}q']^{1/2}\), so that
\(0<a\leq1\).  The state
\begin{equation}
 \sigma_{AB}=a\sigma'_{AB}+(1-a)I_4/4
 \label{app:eq:boundary-rescaling}
\end{equation}
has table \(aT'\), since all the observables are traceless.
The vector \(q'/a\) lies on the boundary of Charlie's ellipse and
\((q'_z/a)(aT')=R_z\) for both settings.  For zero data one may take
\(I_4/4\) and any point on the ellipse boundary.

\subsection{Conditional states and the reduced correlation table}
\label{appsubsec:effective-state}

For a realizing state \(\rho\), the reduced table can be obtained
directly by conditioning on Charlie's qubit.  With \(h=H_C^{-1}q\),
define
\begin{equation}
 D=h_1C_1+h_2C_2 .
 \label{app:eq:effective-charlie-observable}
\end{equation}
The local anticommutation relations give
\(D^2=(h^{\mathsf T}H_Ch)I=I\).  In the \(+1\)-eigenstate of \(D\),
the expectation of \(C_z\) is \((H_Ch)_z=q_z\).
For the original three-qubit state, Eq.~\eqref{eq:raw-slice-factorization}
gives
\begin{equation}
 \Tr[\rho(A_x\tp B_y\tp D)]
 =\sum_z h_z\gamma_{xyz}=T_{xy}.
 \label{app:eq:conditional-correlation-difference}
\end{equation}
The right-hand side requires no additional measurement at Charlie's site.

We use the same construction below when one or two measurement
pairs are degenerate.  Let \(J\) denote the sites on which \(D\)
acts.  For a Hermitian \(D\) satisfying \(D^2=I_J\), define
\begin{equation}
 \begin{aligned}
 P_\pm&=(I_J\pm D)/2,\\
 \rho_\pm&=\Tr_J[(I\tp P_\pm)\rho(I\tp P_\pm)] .
 \end{aligned}
 \label{app:eq:one-degenerate-conditional-states}
\end{equation}
The subnormalized states \(\rho_\pm\) on the remaining sites
are positive and their traces sum to one.  For \(J=\{C\}\) take
\(O=A_x\tp B_y\) and \(U=\tau_3^A\tp I_B\).
For \(J=\{B,C\}\) take \(O=A_x\) and \(U=\tau_3^A\).
In both cases \(U^\dagger O U=-O\), since the longitudinal
operator \(\tau_3^A\) anticommutes with both Alice observables.
Thus the state
\begin{equation}
 \widetilde\sigma=\rho_++U\rho_-U^\dagger
 \label{app:eq:effective-ab-state}
\end{equation}
satisfies
\begin{equation}
 \Tr(\widetilde\sigma O)
 =\Tr[(\rho_+-\rho_-)O]=\Tr[\rho(O\tp D)] .
 \label{app:eq:effective-ab-correlator}
\end{equation}

Equations~\eqref{app:eq:conditional-correlation-difference}
and~\eqref{app:eq:effective-ab-correlator} therefore give a
two-qubit realization of \(T\).  For any such realization
let \(A(u)=\sum_xu_xA_x\) and \(B(v)=\sum_yv_yB_y\), where
\(u,v\in\mathbb R^2\).  The local anticommutation relations give
\begin{equation}
 \begin{aligned}
 0&\leq\big\langle[A(u)\tp I+I\tp B(v)]^2\big\rangle\\
  &=u^{\mathsf T}H_Au+2u^{\mathsf T}Tv+v^{\mathsf T}H_Bv .
 \end{aligned}
 \label{app:eq:gram-necessity}
\end{equation}
This proves necessity of Eq.~\eqref{eq:ab-gram-test}.  For fixed
\(u\) the minimum occurs at \(v=-H_B^{-1}T^{\mathsf T}u\).
Since \(H_B\) is positive definite, the block matrix is positive
semidefinite if and only if its Schur complement is.  Using
Eq.~\eqref{eq:raw-slice-factorization}, one may evaluate the latter
directly from the experimental slices,
\begin{equation}
 \begin{aligned}
 H_A&-TH_B^{-1}T^{\mathsf T}\\
 &=H_A-\sum_{z,z'=1}^2(H_C^{-1})_{zz'}R_zH_B^{-1}R_{z'}^{\mathsf T}.
 \end{aligned}
 \label{app:eq:raw-schur-complement}
\end{equation}
Here the coefficient of \(TH_B^{-1}T^{\mathsf T}\) in the sum
is \(q^{\mathsf T}H_C^{-1}q=1\).  The rank condition on \(G_C\)
must be checked before using this expression.

\subsection{Two-qubit criterion and explicit product realization}
\label{appsubsec:explicit-product-realization}

We now prove sufficiency of Eq.~\eqref{eq:ab-gram-test} and
establish its equivalence to the two-qubit criterion of
Nogami and Lee~\cite{nogamiNecessarySufficientCondition2025}.
This step involves only Alice's and Bob's observables.
Write \(L_P=L(\alpha_P)\), so that \(H_P=L_PL_P^{\mathsf T}\).
The reduced table in the adapted local coordinates is
\(\Omega=(\omega_{ij})=L_A^{-1}TL_B^{-\mathsf T}\).  Hence
\begin{equation}
 H_A-TH_B^{-1}T^{\mathsf T}
 =L_A(I_2-\Omega\Omega^{\mathsf T})L_A^{\mathsf T}.
 \label{app:eq:gram-congruence}
\end{equation}
Since \(L_A\) is invertible, Eq.~\eqref{eq:ab-gram-test} holds
if and only if the larger singular value of \(\Omega\) is at
most one.

To express the same condition in terms of complementary
coherences, define
\begin{equation}
 Z_\epsilon(\Omega):=\omega_{11}-\epsilon\omega_{22}
 +i(\omega_{21}+\epsilon\omega_{12}),\qquad \epsilon=\pm1 .
 \label{eq:bipartite-z-epsilon}
\end{equation}
Let \(\ell_1\geq\ell_2\geq0\) be the two singular values.
Expanding the squared modulus yields
\(\lvert Z_\epsilon\rvert^2=\ell_1^2+\ell_2^2-2\epsilon\det\Omega\).
Since \(\lvert\det\Omega\rvert=\ell_1\ell_2\), the two moduli
are \(\ell_1+\ell_2\) and \(\ell_1-\ell_2\) in some order.
Consequently the two-qubit condition is exactly
\begin{equation}
 |Z_+(\Omega)|+|Z_-(\Omega)|=2\ell_1\leq2 .
 \label{app:eq:bipartite-coherence-test}
\end{equation}

To construct the state, suppose that Eq.~\eqref{eq:ab-gram-test}
holds.  Since the two calibrated directions at either site need
not be orthogonal, we use the dual operators to recover each
entry of \(T\) separately.  For \(P=A,B\), let
\begin{equation}
 \widetilde P_i=\sum_j(H_P^{-1})_{ij}P_j,\qquad
 \tfrac12\Tr(\widetilde P_iP_j)=\delta_{ij}.
 \label{app:eq:dual-observables}
\end{equation}
The Hermitian operator
\begin{equation}
 F=\sum_{x,y=1}^2 T_{xy}\widetilde A_x\tp\widetilde B_y
 \label{app:eq:correlation-operator}
\end{equation}
then satisfies
\(\Tr[F(A_x\tp B_y)]/4=T_{xy}\).

The four correlators are now fixed.  To obtain a positive
semidefinite state, we still have to choose the diagonal
populations.  In the adapted local coordinates,
\(\widetilde P_i=\sum_j(L_P^{-\mathsf T})_{ij}\tau_j^P\), so
\(F=\sum_{ij}\omega_{ij}\tau_i^A\tp\tau_j^B\).
Each term flips both qubits.  The ordered pairs
\((\ket{00},\ket{11})\) and \((\ket{01},\ket{10})\) therefore
give two independent blocks of \(F\).  Their complementary coherences
are \(Z_+\) and \(Z_-\) of Eq.~\eqref{eq:bipartite-z-epsilon}.

We first determine the minimum population required by each
coherence.  Consider the corresponding block of \(4\sigma_{AB}\),
so that its lower off-diagonal entry is \(Z_\epsilon\).
For real diagonal entries \(a,b\), we have
\[
 \begin{pmatrix}a&Z_\epsilon^*\\ Z_\epsilon&b\end{pmatrix}
 \succeq0
 \quad\Longleftrightarrow\quad
 a,b\geq0,\quad ab\geq |Z_\epsilon|^2 .
\]
Hence \(a+b\geq2\sqrt{ab}\geq2|Z_\epsilon|\).
The minimum trace is attained precisely when
\(a=b=|Z_\epsilon|\).  We can therefore complete each block
of \(F\) by adding \(|Z_\epsilon|I_2\).

The two diagonal contributions together give the absolute
value \(|F|=(F^2)^{1/2}\).  Indeed, each block \(F_\epsilon\)
squares to \(|Z_\epsilon|^2I_2\).  Thus
\begin{equation}
 F_\epsilon=
 \begin{pmatrix}0&Z_\epsilon^*\\Z_\epsilon&0\end{pmatrix},
 \qquad |F_\epsilon|=|Z_\epsilon|I_2 ,
 \quad \epsilon=\pm1 ,
 \label{app:eq:ab-construction-coherences}
\end{equation}
and \(|F|+F\succeq0\).  Dividing by four gives a block of
trace \(2|Z_\epsilon|/4=|Z_\epsilon|/2\) for each pair.
By Eq.~\eqref{app:eq:bipartite-coherence-test}, the remaining
trace is
\begin{equation}
 \delta:=1-\tfrac14\Tr|F|
 =1-\tfrac12(|Z_+|+|Z_-|)\geq0 .
 \label{app:eq:ab-construction-delta}
\end{equation}
This is the two-qubit counterpart of the construction in the
proof of Theorem~\ref{thm:fixed-measurement-realizability} in
Sec.~\ref{sec:fixed-measurement-quantum}.  There, the bound
\(d_s\geq r_s\) requires each of the four sector blocks to have
trace at least \(r_s/4\).  Here the two complementary pairs play the
same role.  As in Eq.~\eqref{eq:constructive-sector-populations-main},
we choose to distribute the remaining trace equally.  Adding
\(\delta/4\) to each diagonal entry gives
\begin{equation}
 \sigma_{AB}=\tfrac14(\delta I_4+|F|+F).
 \label{app:eq:explicit-ab-state}
\end{equation}

The resulting state is positive semidefinite and has unit trace.
Both \(|F|\) and \(I_4\) are diagonal in the adapted
computational basis, whereas
\(A_x\tp B_y\) has zero diagonal.  Thus the added populations
leave all four correlators unchanged,
\begin{equation}
 \Tr[\sigma_{AB}(A_x\tp B_y)]=T_{xy}.
 \label{app:eq:ab-construction-correlators}
\end{equation}

For Charlie use the operator in
Eq.~\eqref{app:eq:effective-charlie-observable} and take
\begin{equation}
 \varrho_C=\tfrac12(I_C+D).
 \label{app:eq:explicit-charlie-state}
\end{equation}
Since \(D\) is traceless and \(D^2=I_C\), this is a pure state.
Its expectations are
\(\Tr(\varrho_CC_z)=(H_Ch)_z=q_z\).
Hence
\begin{equation}
 \Tr[(\sigma_{AB}\tp\varrho_C)(A_x\tp B_y\tp C_z)]
 =T_{xy}q_z=\gamma_{xyz}.
 \label{app:eq:product-correlator-reconstruction}
\end{equation}
For the aligned slices of
Corollary~\ref{cor:canonical-bipartite-reduction},
\(q=(1,\cos\alpha_C)^{\mathsf T}\) gives \(h=(1,0)^{\mathsf T}\)
and \(D=C_1\).

\subsection{Relation to the three-qubit sector criterion}
\label{appsubsec:sector-reduction}

For completeness, we recover the same two-qubit condition from
Theorem~\ref{thm:fixed-measurement-realizability}.
Let \(W_C\) denote the mode-\(C\) unfolding of \(w_{ijk}\), with
rows ordered as in Eq.~\eqref{eq:charlie-mode-unfolding}.
The coordinate transformation of
Sec.~\ref{sec:fixed-measurement-quantum} gives
\begin{equation}
 W_C=(L_B^{-1}\tp L_A^{-1})G_C L_C^{-\mathsf T}.
 \label{eq:charlie-coordinate-relations}
\end{equation}
Both transformations are invertible, so
\(\rank W_C=\rank G_C\).  Applying them to
Eq.~\eqref{eq:raw-slice-factorization} gives
\begin{equation}
 w_{ijk}=\omega_{ij}n_k,\qquad n=L_C^{-1}q,\qquad
 n^{\mathsf T}n=1 ,
 \label{eq:rank-one-slice-factorization}
\end{equation}
where the last equality follows from the ellipse normalization.
Substitution into Eq.~\eqref{eq:zeta-epsilon-eta} yields
\begin{equation}
 \begin{aligned}
 \zeta_{\epsilon\eta}&=(n_1+i\eta n_2)Z_\epsilon(\Omega),\\
 \sum_{\epsilon,\eta}|\zeta_{\epsilon\eta}|
 &=2\bigl(|Z_+(\Omega)|+|Z_-(\Omega)|\bigr).
 \end{aligned}
 \label{eq:rank-one-zeta-factorization}
\end{equation}
Each three-qubit sector coherence is thus a two-qubit
complementary coherence multiplied by a unit phase.
The four sector magnitudes occur in two equal pairs.  Their
sum is at most four precisely when
Eq.~\eqref{app:eq:bipartite-coherence-test} holds.
This recovers Eq.~\eqref{eq:ab-gram-test} independently of
the conditional-state argument.

\subsection{Degenerate measurement pairs}
\label{appsubsec:degenerate-realizations}

At a degenerate site \(P\), the operator identity \(P_2=s_PP_1\)
contributes a factor \(s_P^{x_P-1}\) at setting \(x_P\).
The cases below cover all placements by simultaneous permutations
of the parties and their setting indices.

If only Charlie's pair is degenerate, impose \(R_2=s_CR_1\)
and take \(D=C_1\) in
Eq.~\eqref{app:eq:one-degenerate-conditional-states}.
Equation~\eqref{app:eq:effective-ab-correlator} gives a two-qubit
state realizing \(R_1\).  The Schur complement condition becomes
\begin{equation}
 H_A-R_1H_B^{-1}R_1^{\mathsf T}\succeq0 .
 \label{eq:single-degenerate-bipartite-condition}
\end{equation}
Conversely, use Eq.~\eqref{app:eq:explicit-ab-state} with \(T=R_1\)
and tensor the resulting state with \((I_C+C_1)/2\).
This reproduces both slices for either sign.

If Bob's and Charlie's pairs are both degenerate and Alice's
pair is nondegenerate, the data must satisfy
\begin{equation}
 \gamma_{xyz}=s_B^{y-1}s_C^{z-1}g_x,\qquad g_x=\gamma_{x11}.
 \label{eq:two-degenerate-data-pattern}
\end{equation}
Taking \(D=B_1\tp C_1\) in
Eq.~\eqref{app:eq:effective-ab-correlator} gives a single-qubit
state with expectations \(g_1,g_2\).  Its transverse Bloch
components are \(m_1=g_1\) and
\(m_2=(g_2-\cos\alpha_A\,g_1)/\sin\alpha_A\).
The condition \(m_1^2+m_2^2\leq1\) is precisely
\begin{equation}
 g_1^2+g_2^2-2\cos\alpha_A\,g_1g_2\leq\sin^2\alpha_A .
 \label{eq:single-qubit-ellipse-main}
\end{equation}
Conversely, the state
\((I_A+m_1\tau_1^A+m_2\tau_2^A)/2\), tensored with
\(+1\)-eigenstates of \(B_1\) and \(C_1\), realizes
Eq.~\eqref{eq:two-degenerate-data-pattern}.

If all three pairs are degenerate, put \(g=\gamma_{111}\).
The sign relations and the unit norm of \(A_1\tp B_1\tp C_1\)
give
\begin{equation}
 \gamma_{xyz}=s_A^{x-1}s_B^{y-1}s_C^{z-1}g,\qquad |g|\leq1 .
 \label{eq:three-degenerate-data-pattern}
\end{equation}
Taking \((I_A+gA_1)/2\) on Alice and the same two eigenstates
on Bob and Charlie realizes these data.

\subsection{Singular-limit interpretation}
\label{appsubsec:singular-slice-limit}

For \(0<\alpha_C<\pi\), Eq.~\eqref{eq:adapted-local-frames}
gives the transverse slice
\begin{equation}
 \begin{aligned}
 f_{xy}&=\frac{\gamma_{xy2}-\cos\alpha_C\,\gamma_{xy1}}
                  {\sin\alpha_C}\\
 &=\Tr[\rho(A_x\tp B_y\tp\tau_2^C)],\qquad |f_{xy}|\leq1 .
 \end{aligned}
 \label{app:eq:bounded-singular-quotient}
\end{equation}
The aligned-slice condition \eqref{eq:aligned-slice-reduction}
sets \(f_{xy}=0\) for every \(x,y\) at a nondegenerate pair.
At either endpoint only \(R_2=\pm R_1\) is fixed by the operator
identity.

For example, fix a nonzero realizable two-qubit table \(T_0\)
and let \(C_1=X\), \(C_2=\cos\alpha_C X+\sin\alpha_C Y\).
Tensor a realization of \(T_0\) with
\((I_C+pX+tY)/2\), where \(p^2+t^2\leq1\).  The resulting slices are
\begin{equation}
 R_1=pT_0,\qquad
 R_2=(p\cos\alpha_C+t\sin\alpha_C)T_0 .
 \label{app:eq:singular-path-example}
\end{equation}
For fixed \(0<|p|<1\), different choices of \(t\) give the same
endpoint records and different transverse slices \(tT_0\).
Taking \(t=\sqrt{1-p^2}\sin(1/\sin\alpha_C)\) gives a bounded
transverse slice with no limit at either endpoint.

\section{Numerical validation and reproducibility}
\label{app:numerical-methods}

The numerical study provides a finite-precision audit of the analytical formulas 
and constructive results. For each tested correlation direction 
$\widehat{\gamma}\in\mathbb{R}^{8}$ with $\lVert\widehat{\gamma}\rVert_{2}=1$
and each fixed measurement configuration $\mathcal{M}$, the radial boundary 
obtained from Theorem~\ref{thm:fixed-measurement-realizability} was compared
with the direct state semidefinite program
\begin{align}
t_{\mathrm{SDP}}=\max_{\rho,t}\quad &t \nonumber\\
\text{subject to}\quad
&\rho\succeq0,\qquad
\operatorname{Tr}\rho=1,\qquad
t\geq0, \nonumber\\
&\operatorname{Tr}\!\left[
\rho\left(A_x\otimes B_y\otimes C_z\right)
\right]
  =t\widehat{\gamma}_{xyz}, \nonumber\\[-2pt]
  &x,y,z\in\{1,2\}.
\end{align}
This comparison evaluates the same radial membership problem through the analytical 
sector criterion and direct density-matrix optimization. The states constructed in
Theorems~\ref{thm:fixed-measurement-realizability},
\ref{thm:exact-bsp-sector-body}, and~\ref{thm:bipartite-reduction} were also
evaluated through their Hermiticity, positivity,
trace normalization, and agreement with all eight prescribed correlators.

The numerical audit additionally covers the rank-at-most-one
mode-unfolding
reductions, measurement configurations containing one, two, or three degenerate 
local pairs, and measurement geometries approaching the singular endpoints. 
The samples include interior, boundary, and exterior correlation points together 
with randomly generated physical states. All \NumericalTotalCaseCount{} tested cases satisfied the 
numerical tolerances documented in the repository. The largest observed discrepancy 
between the analytical and semidefinite-program radial boundaries was $\NumericalRadialMaxAbsError$. 
The maximum residual for the analytical interior and boundary constructions was 
$\NumericalReconstructionMaxCorrelationResidual$, 
and the maximum round-trip residual in the near-singular conditioning suite was 
$\NumericalConditioningMaxRoundtripAbs$. These quantities report the finite-sample maxima observed in the 
corresponding test suites.

The source code, solver settings, random seeds, and computational records are
openly available in a public repository~\cite{maTripartiteFixedMeasurementNumerics2026}.
The repository contains the software environment, solver settings and tolerances, 
master random seed, sampling specifications, per-case records, and scripts reproducing 
the numerical values reported above.

% Retain the APS bibliography spacing and bookmark without its decorative rule.
\makeatletter
\def\bib@device#1#2{%
  \phantomsection
  \addcontentsline{toc}{section}{\protect\numberline{}\refname}%
}
\makeatother

\bibliography{main.bbl}

\end{document}